\documentclass[sigconf]{acmart}
\AtBeginDocument{%
  }

\copyrightyear{2027}
\acmYear{2027}
\setcopyright{cc}
\setcctype{by}
\acmConference[CHI '27]{Proceedings of the 2027 CHI Conference on Human Factors in Computing Systems}{May 10--14, 2027}{Pittsburgh, PA, USA}
\acmBooktitle{Proceedings of the 2027 CHI Conference on Human Factors in Computing Systems (CHI '27), May 10--14, 2027, Pittsburgh, PA, USA}
\acmDOI{10.1145/3856830.3875857}
\acmISBN{979-8-4007-3071-9/2027/05}

\usepackage{framed}
\usepackage{multirow}
\usepackage{enumitem}
\usepackage{siunitx}

\colorlet{revisioncolor}{black} 
\newcommand{\revise}[1]{\textcolor{revisioncolor}{#1}}

\newcommand{\ignore}[1]{}

\usepackage{xspace}
\newcommand{\etal}{\emph{et al.}\xspace}
\newcommand{\paratitle}[1]{\vspace{1.0ex}\noindent\textbf{#1}}
\newcommand{\ie}{\textit{i.e.,}~}
\newcommand{\eg}{\textit{e.g.,}~}

\newcommand{\contrastns}{\multicolumn{2}{c}{\textcolor[gray]{0.45}{n.s.}}}
\acmSubmissionID{9446}

\begin{document}

\title{Back from the Future: Simulation-Grounded Foresight for Consequential Decisions with LLM Agents}

\author{Gaole He}
\authornote{These authors contributed equally to this work.}
\affiliation{%
  \institution{National University of Singapore}
  \city{Singapore}
  \country{Singapore}}
\email{hegaole@nus.edu.sg}

\author{Yifan Zhang}
\authornotemark[1]
\affiliation{%
  \institution{National University of Singapore}
  \city{Singapore}
  \country{Singapore}}
\email{yifan.zhang\_@u.nus.edu}

\author{Tianle Ren}
\affiliation{%
  \institution{National University of Singapore}
  \city{Singapore}
  \country{Singapore}}
\email{ren.tianle@u.nus.edu}

\author{Ying Huang}
\affiliation{%
  \institution{National University of Singapore}
  \city{Singapore}
  \country{Singapore}}
\email{ying.h@u.nus.edu}

\author{Brian Y. Lim}
\authornote{Corresponding author.}
\affiliation{%
  \institution{National University of Singapore}
  \city{Singapore}
  \country{Singapore}}
\email{brianlim@nus.edu.sg}


\begin{abstract}
LLM agents are shifting AI from advising people to acting on their behalf through multi-step workflows. 
Agents with tool-use capabilities exemplify this shift, but consequential or irreversible actions warrant human approval.
Approval alone does not ensure meaningful oversight: users often see agent proposals without information about downstream consequences. 
Assessing these proposals under epistemic uncertainty requires users to mentally simulate how they may unfold and what alternatives might achieve, \revise{potentially encouraging deference to imperfect agents}.
To address this gap, we introduce Forescape\footnote{\url{https://github.com/RichardHGL/Forescape_CHI2027}}, a pluggable decision-support layer that provides simulation-grounded foresight for consequence-informed decision making.
An empirical study (N=281) \revise{compared actions alone with} four foresight presentations varying \revise{the presence of} utility and rationale information. Foresight significantly improved human–agent team performance and reliance calibration\revise{, with utility information improving correct override in exploratory analyses.} 
By operationalizing calibrated reliance within agentic workflows, our study informs the design and evaluation of effective oversight in human-agent collaboration.
\end{abstract}




\maketitle

\section{Introduction}
Large language model (LLM) agents are shifting AI from systems that advise people to systems that can act on their behalf.
LLM agents with tool-use capabilities~\cite{schick2023toolformer,yao2023react} exemplify this shift\revise{. T}hey translate high-level natural language requests into sequences of tool calls and carry out multi-step workflows across everyday and professional settings. 
\revise{Consequential or irreversible actions within these agentic workflows may still require human approval~\cite{mozannar2025magentic-ui,zhou2026should}, with approval gates pausing execution for user review. 
At these gates, human oversight involves reviewing the agent's proposal and deciding whether to approve it, pursue another course of action, or provide instructions to steer the agent.}
Retaining authority over this decision, however, does not necessarily ensure informed decision making, which requires considering possible courses of action and anticipating their consequences before acting~\cite{dewey1922human}.



\begin{figure*}[htbp]
    \centering
    \includegraphics[width=.9\textwidth]{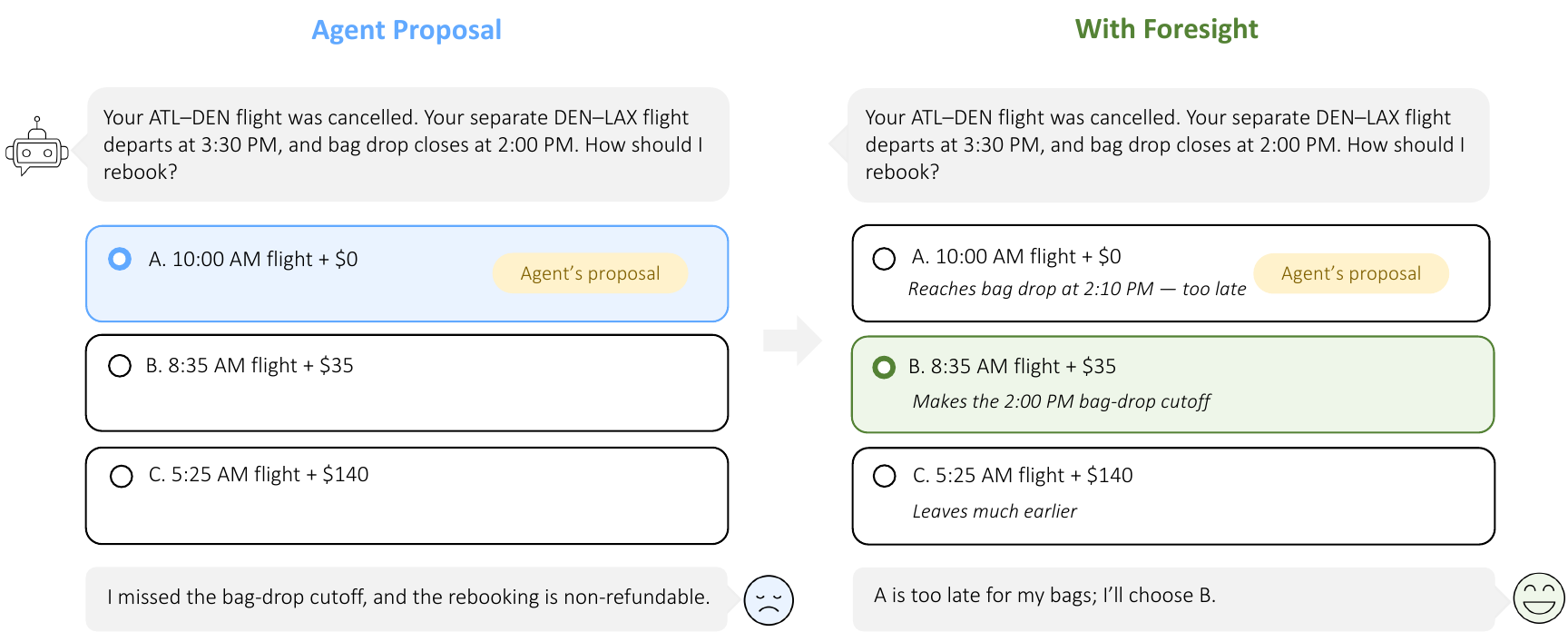}
    \caption{Motivating example of the oversight gap addressed by foresight. With candidate actions alone (left), the agent proposal appears attractive but causes the user to miss a downstream bag-drop cutoff. Simulation-grounded foresight (right) makes this consequence and the trade-offs among alternatives explicit before commitment, supporting an informed override.}
    \label{fig:motivation}
    \Description{A two-panel flight-rebooking example. In the left panel, the agent proposes and the user selects a no-cost 10:00 AM replacement flight from Atlanta to Denver; after commitment, the user learns that the arrival is too late for the 2:00 PM bag-drop cutoff of a separate onward flight. In the right panel, consequence previews are shown for three replacement flights: the proposed 10:00 AM flight misses the cutoff, the 8:35 AM flight costing 35 dollars meets it, and the 5:25 AM flight costing 140 dollars leaves much earlier. The user selects the 8:35 AM alternative.}
\end{figure*}

\revise{Users need to understand not only the proposed action's immediate effects, but also how the task may unfold afterward and whether their request can still be fulfilled.}
Figure~\ref{fig:motivation} illustrates this problem through a flight-rebooking scenario\revise{. A}fter the user's ATL-DEN flight is canceled, the agent recommends a replacement that costs nothing extra and therefore appears attractive.
Following this proposal, however, would bring the user to Denver after the bag-drop cutoff for their separate DEN-LAX flight. 
Without such prospective information, users have to anticipate downstream consequences on their own, often with only partial visibility into the agent's work~\cite{passi2025agentic,dhanorkar2026human}. 
This epistemic uncertainty~\cite{walker2003defining} leaves users responsible for the decision without sufficient evidence to assess the agent's proposal and calibrate their reliance on it. 
Users may therefore defer to a flawed proposal whose problems become visible only after commitment.

In decision making research, mental simulation has been recognized as a practical way to evaluate possible actions\revise{. P}eople imagine what may follow from an action and consider a different course when the anticipated outcome is undesirable~\cite{klein1993decision,bulley2018functions}. 
Research on feedforward~\cite{vermeulen2013crossing} similarly emphasizes communicating an action's expected effects before execution. 
Recent LLM agent planning methods provide computational mechanisms for exploring possible futures, using model-based lookahead to anticipate future states~\cite{hao2023reasoning,gu2025webdreamer} and environment-grounded tree search to explore executable action trajectories~\cite{zhou2024language,koh2024tree}.
Combining these perspectives suggests an opportunity to \revise{support human oversight by externalizing prospective reasoning} at consequential decision points. 
\revise{A decision-support layer could generate executable alternatives, simulate how the task may unfold after each option, and synthesize the resulting consequence evidence for human judgment.}
We refer to \revise{the synthesized consequence information} as \textit{simulation-grounded foresight} and investigate its effects through the following research questions:
\begin{itemize}
    \item \textbf{RQ1}: How does simulation-grounded foresight affect human-agent team performance?
    \item \textbf{RQ2}: How does simulation-grounded foresight affect users’ calibrated reliance on agent proposals?
\end{itemize}

To investigate these questions, we developed Forescape, a pluggable decision-support layer for approval gates in LLM agent workflows. 
The name combines \textit{foresight} and \textit{landscape}, reflecting how Forescape presents a landscape of executable alternatives and their simulation-grounded downstream consequences.
Forescape supports \textbf{consequence-informed decision making} by \revise{providing simulated consequences for the agent's proposal and executable alternatives}. 
\revise{Prior literature~\cite{miller2023explainable,le2024towards} and a formative study examining how users interpreted and compared simulated consequences jointly informed four design guidelines. 
All foresight presentations provided outcome information describing anticipated consequences.
We further explored two forms of support as informed by literature~\cite{lim2009assessing,lim2010toolkit} and formative findings:}
\textbf{utility information} supports assessment of their implications, 
and \textbf{rationale information} supports interpretation of their relevance to the task. 
\revise{Beyond examining the overall effects of foresight, we investigate how these forms of support contribute to reliance calibration through an additional exploratory research question:}
\begin{itemize}
    \item \revise{\textbf{RQ3}: How does users' calibrated reliance on agent proposals vary across foresight presentations with different combinations of utility and rationale information?}
\end{itemize}

\revise{In a between-subjects study ($N=281$), we compared four foresight presentations with a No Foresight baseline showing the same candidate actions without foresight to address RQ1 and RQ2. 
The four foresight presentations varied utility and rationale information in a $2\times2$ design to explore their contributions to reliance calibration (RQ3).
}
Our study shows that simulation-grounded foresight can improve both human-agent team performance and the calibration of users' reliance on agent proposals. 
Compared with candidate actions alone, foresight helped participants override suboptimal or problematic proposals substantially more often while maintaining high adherence to optimal proposals---a pattern consistent with better calibrated reliance on the agent's proposals. 
\revise{In exploratory comparisons, Explanatory Foresight, which combined utility and rationale information, showed the highest observed team performance and a significantly higher correct override rate than each of the other three foresight conditions. 
Factorial analyses identified a positive overall effect of utility on correct override, but no significant overall effects of rationale or their interaction.
}
\revise{Participants' feedback highlighted how} utility information supported cross-option comparison \revise{and rationale annotations helped them check consequences against task requirements.
Participants still needed to weigh priorities and judge whether the evidence was sufficient.}
These findings suggest that effective foresight is not simply a matter of exposing possible outcomes; its value also depends on how consequence evidence is organized to support comparison and interpretation.

In summary, our contributions are threefold:

\begin{itemize}
    \item \textbf{Simulation-Grounded Foresight.} We introduce an approach to consequential decision support and instantiate it in Forescape, which provides simulation-grounded foresight for an agent's proposal and executable alternatives.

    \item \textbf{Foresight Design.} \revise{We articulate four design guidelines for presenting simulated consequences as decision support, and operationalize utility and rationale information to help users compare options, evaluate consequences, and relate them to task requirements and preferences.}

    \item \textbf{Empirical Evidence.} We operationalize calibrated reliance to evaluate agentic oversight, showing that foresight improves human-agent team performance and increases correct overrides of suboptimal proposals while maintaining high adherence to optimal proposals.
\end{itemize}

\section{Background and Related Work}
\label{sec-related}

We position our work at the intersection of human oversight in human-agent collaboration (\S\ref{sec-rel-oversight}), calibrated reliance in AI-assisted decision making (\S\ref{sec-rel-reliance}), and prospective decision support through feedforward and simulation (\S\ref{sec-rel-prospective}). 
These areas inform our investigation of simulation-grounded foresight for consequential decisions in agentic workflows.

\subsection{Human Oversight in Human-Agent Collaboration}
\label{sec-rel-oversight}
Tool-use LLM agents~\cite{schick2023toolformer,yao2023react} extend AI support beyond producing a specific output by combining language-based planning with tools to carry high-level goals through multi-step workflows. 
Human-agent collaboration can therefore take a hybrid form: users set goals and contribute contextual judgment, while agents carry out portions of planning and execution with opportunities for human review, redirection, or takeover~\cite{he2025plan,feng2026cocoa}.
However, retaining opportunities to intervene does not ensure that users can exercise them effectively. 
Delegating execution reduces the need for continuous attention but can leave users out of the loop when they must later review or approve an action~\cite{endsley1995out}. 
At that point, users may need to reconstruct what the agent has done and how intermediate results have changed the task~\cite{dhanorkar2026human}, while deciding whether its proposed course remains aligned with their goals and whether intervention is warranted~\cite{passi2025agentic}. \revise{These challenges relate to \textit{situational awareness}~\cite{endsley1995toward}, which involves perceiving relevant states, understanding their meaning, and anticipating how they may evolve.}

This challenge has motivated interaction designs that make agentic workflows more inspectable and controllable~\cite{wu2022ai,chan2024visibility,he2025plan,feng2026cocoa}. 
Externalizing plans, steps, and intermediate results can help users understand task progress and revise parts of the workflow~\cite{wu2022ai,he2025plan,chan2024visibility,khurana2025me}. 
Because visibility alone may still leave users with incomplete mental models~\cite{brachman2025building}, systems such as Cocoa~\cite{feng2026cocoa} and Magentic-UI~\cite{mozannar2025magentic-ui} combine process transparency with shared-control mechanisms for co-planning, feedback, pausing, and takeover. 
Action guards and confirmation points \revise{support human oversight} by returning decision authority before sensitive operations~\cite{mozannar2025magentic-ui}, while recent work~\cite{zhou2026should} examines where such interruptions should occur to balance user burden against delayed error detection.
These designs improve workflow awareness and control, with approval gates providing a practical point for human intervention.

Prior work on agentic oversight has largely focused on making workflows observable and controllable, with less attention to helping users evaluate a pending action before commitment. 
\revise{At consequential decision points, human oversight involves reviewing the agent's proposal and deciding whether to approve it, choose another action, or provide instructions to steer the agent. 
Forescape provides simulation-grounded foresight for assessing the proposal and executable alternatives, thereby extending support for human-agent oversight from enabling intervention toward supporting informed intervention.}

\subsection{Calibrating Reliance in AI-Assisted Decision Making}
\label{sec-rel-reliance}

\revise{One behavioral dimension of effective oversight concerns whether users follow optimal agent proposals and intervene when proposals are suboptimal or problematic.}
This behavior connects agentic oversight to \textbf{calibrated reliance}, expressed through whether and how users act on AI advice~\cite{lee2004trust}. 
Reliance is calibrated when users accept correct or optimal advice while rejecting incorrect or suboptimal advice~\cite{schemmer2022should,schemmer2023appropriate}, helping prevent both over-reliance and under-reliance and supporting complementary team performance~\cite{hemmer2021human,hemmer2025complementarity,lai2021towards}.

Prior work has pursued reliance calibration through both information and interaction support~\cite{lai2021towards,he2024err}. 
Information accompanying AI advice---including performance feedback~\cite{Lu-CHI-2021,he2023knowing}, confidence and uncertainty communication~\cite{Zhang-FAT-2020,Sunnie-FAccT-2024,salimzadeh2024dealing}, and explanations~\cite{wang2021explanations,rong2023towards,he2025conversational}---can shape user reliance on AI advice. 
Explainable AI (XAI) is particularly relevant to reliance calibration because it seeks to make the basis of AI advice more understandable and assessable.
Explanations can reduce under-reliance or over-reliance in some settings~\cite{wang2021explanations,vasconcelos2023explanations,he2027error}, but do not consistently improve team performance and may make incorrect advice more persuasive~\cite{bansal2021does,buccinca2021trust}. 
Complementary interaction-based approaches use tutorials~\cite{Chiang-IUI-2022,liu2021understanding} or cognitive forcing functions~\cite{buccinca2021trust,ma2025towards} to expose system limitations and encourage deliberation. 
Despite these differences, most studies examine whether users accept or revise a single prediction or piece of advice, often relative to an unaided initial judgment. 
At an agentic approval gate, AI advice takes the form of a proposed action presented for user approval; reliance is expressed through whether users accept it, choose an alternative action, or further steer the agent~\cite{he2025plan,mozannar2025magentic-ui}.

Building on this decision setting, Forescape augments the approval gate with executable alternatives and simulation-grounded foresight about their consequences.
This design draws on Evaluative AI's emphasis on providing evidence that helps people assess candidates without prescribing a choice~\cite{miller2023explainable}. 
Rather than explaining the agent's internal reasoning, Forescape helps users compare the agent's proposal with executable alternatives based on their anticipated outcomes.
We thereby extend calibrated reliance beyond accepting or revising AI advice to consequence-informed decisions about whether to follow an agent proposal, select an alternative action, or further steer the workflow.


\subsection{Prospective Decision Support through Feedforward and Simulation}
\label{sec-rel-prospective}
Calibrating reliance in an agentic workflow requires users to consider an agent proposal's downstream consequences, not only whether it appears reasonable at the current step~\cite{baier2026explanations}. 
Building on model-based planning~\cite{m2023model}, research on LLM agents has explored how agents can look ahead before acting. 
Some approaches use language models as world models to anticipate future states and rewards~\cite{hao2023reasoning}. 
Others plan longer-horizon trajectories from accumulated feedback~\cite{liu2024reason} or simulate the outcomes of candidate actions before execution~\cite{gu2025webdreamer}.
Tree search methods make this exploration explicit\revise{. L}anguage Agent Tree Search~\cite{zhou2024language} combines Monte Carlo tree search with LLM reasoning and environmental feedback, while related work~\cite{koh2024tree} searches over executable trajectories in interactive environments. 
Across this research, possible futures mainly help agents evaluate options, prune branches, and select actions. 
Human oversight poses a different question: \textit{how should this information be presented to help people assess the proposal and decide what to do next?}

Research on prospection~\cite{bulley2018functions} and mental simulation~\cite{klein1993recognition} examines how anticipated futures inform current decisions. 
Prior systems support such prospective judgment in several ways. 
Feedforward communicates an action's expected effects before it is performed~\cite{vermeulen2013crossing}, what-if tools support exploration of alternative outcomes~\cite{gathani2025if}, and predicted-outcome explanations present anticipated consequences at decision time~\cite{jakubik2022empirical}.
How these futures are presented can shape reliance and decision strategies. \revise{P}redicted outcomes can increase reliance even when AI advice was incorrect~\cite{jakubik2022empirical}, while representations of multiple forecasts influenced the strategies users adopted~\cite{sarma2025more}. 
Recent generative systems further support branching exploration of possible scenarios~\cite{carl2026branching}. 
\revise{In AI impact assessment, AHA!~\cite{buccinca2023aha} elicits concrete examples of potential harms from crowds and language models to support practitioners' reflection.
Farsight~\cite{wang2024farsight} brings this anticipatory support into AI prototyping, enabling users to explore and edit generated use cases, stakeholders, and harms.} 
Collectively, this line of work indicates that supporting prospective judgment depends on how anticipated consequences are presented and connected to the decision at hand.

Prior research uses possible futures to improve agent planning~\cite{hao2023reasoning,zhou2024language} and to support human exploration of long-horizon scenarios and systemic risks~\cite{carl2026branching,frohling2026agent}. 
How prospective information can support action-level oversight during human-agent task execution remains underexplored. 
Forescape addresses this gap by presenting anticipated consequences for both the agent proposal and executable alternatives, helping users compare their implications at consequential decision points. 
\revise{We examine how simulation-grounded foresight affects calibrated reliance and human-agent team performance.
We additionally explore differences among four foresight presentations that all describe anticipated outcomes while varying the provision of utility and rationale information.}

\section{Method: Designing Forescape}
Designing Forescape involved two complementary problems: generating simulation-grounded evidence about the downstream consequences of candidate actions, and presenting that evidence to support consequential decisions before commitment.
We first describe Forescape's \textbf{Diverge-Simulate-Foresight} pipeline, which produces simulation-grounded consequence evidence for the candidate actions. 
Building on this technical foundation, we developed initial presentation prototypes and conducted a formative study \revise{to understand how users inspected anticipated consequences and compared candidate actions.}
The study findings, together with prior literature, informed four design guidelines.
We then \revise{developed four foresight presentations that all provide anticipated outcome information, while varying the provision of utility and rationale information}.

\subsection{Simulation-Grounded Foresight Pipeline}

\begin{figure*}[htbp]
    \centering
    \includegraphics[width=.95\textwidth]{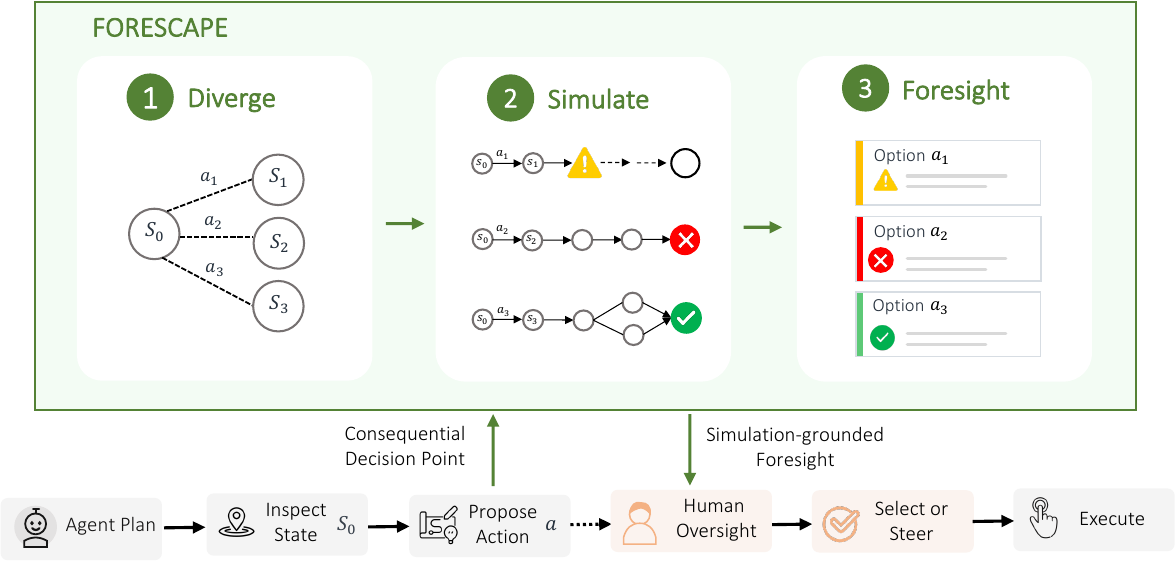}
    \caption{Forescape's Diverge-Simulate-Foresight pipeline. It generates executable candidates ${a_1,a_2,a_3}$ containing the agent proposal $a$, simulates how the workflow may unfold after each action (\eg executing $a_1$ transitions the environment from $s_0$ to $s_1$, from which the bounded simulation continues), and synthesizes the resulting evidence into foresight to support users.
    }
    \label{fig:concept}
    \Description{A process diagram places Forescape above an agent workflow that proceeds from planning and state inspection to an agent proposal, human oversight, and execution. At a consequential decision point, Diverge forms three executable candidates, $a_1$, $a_2$, and $a_3$, including the agent proposal $a$. Executing each candidate transitions the current state $s_0$ to a corresponding state, such as $s_1$ after $a_1$. Simulate continues bounded exploration from these resulting states and identifies possible subsequent outcomes. Foresight summarizes the simulation evidence for the three candidates using warning, failure, and success indicators. This information is returned to the human oversight step, where the user can select an action or steer the agent before execution.}
\end{figure*}

Forescape operates at an agent's pre-execution approval gate, supporting human oversight before a proposed irreversible action changes the real task environment.
\revise{The agent handles reversible operations}, such as information retrieval, \revise{without requiring user approval.} 
When the agent proposes an action that may create persistent effects that are difficult to reverse, Forescape keeps the proposed action paused before execution and invokes the \textbf{Diverge-Simulate-Foresight} pipeline shown in Figure~\ref{fig:concept}.
\revise{The pipeline generates executable alternatives to the agent's proposal, simulates how the task may unfold after each candidate action, and synthesizes the resulting evidence into foresight.}
The user then decides whether to accept the agent's proposal, select an alternative, or \revise{provide instructions} to steer the agent toward another course of action. 
Only after this decision is the chosen action executed in the real task environment and the agent workflow resumed.

\paratitle{Generating Executable Alternatives (\emph{Diverge})}. 
At an irreversible action gate, 
Forescape \revise{forms} a candidate set containing the agent's original proposal and \revise{two} executable alternatives from the current task state. 
\revise{The alternatives are intended to expose strategically different ways of proceeding, rather than minor variations of the proposal.} 
Motivated by prior work that diversifies search in plan space to avoid redundant solution paths~\cite{wang2025planning}, Forescape varies the underlying strategy before asking the agent to produce a concrete action.
To diversify the candidate set, Forescape considers several complementary strategies, including \emph{acting immediately}, \emph{first gathering information that could change the decision}, \emph{satisfying a necessary prerequisite}, and \emph{pursuing the same objective through a different mechanism}. 
Each applicable \revise{strategy} is translated into an executable action using the agent's available tools and task context.
Forescape removes exact duplicate actions, identified by matching tool names and arguments, and retains up to three unique candidates. 


\paratitle{Simulating Candidate Trajectories (\emph{Simulate})}. 
For each candidate action, Forescape creates a separate sandbox initialized from the same pre-commit task state and executes the candidate there without modifying the real environment. 
From the resulting state, an agent or subagent \revise{continues the task using the available tools, producing one bounded simulation trajectory for each candidate}.
\revise{The trajectory records} subsequent actions, tool and environment responses, \revise{and} intermediate state changes. 
\revise{Simulation} ends when the candidate's relevant consequences become observable, a task-relevant stopping condition is reached, or the resource limit is reached. 
Forescape adapts the environment-grounded rollout used in recent LLM agent tree search methods~\cite{zhou2024language,koh2024tree}. 
Whereas these methods use rollouts to guide autonomous search and action selection, Forescape rolls out only the small candidate set produced by Diverge and preserves the resulting evidence for human judgment. 
Subsequent tool calls are evaluated within the sandbox, and the trajectory preserves both successful and failed exploratory steps, including validation errors and unmet prerequisites, \revise{alongside} any subsequent actions and state changes observed during the rollout.
\revise{The resulting trajectory, including these failures, is} passed forward as evidence for foresight synthesis.

\paratitle{\revise{Synthesizing Consequence Information} (\emph{Foresight})}.
Bounded simulation trajectories contain detailed sequences of agent actions, tool responses, and environment changes that are too extensive to present directly at a decision point. 
Forescape therefore separates deriving consequence evidence from deciding how that evidence should be presented. 
For each candidate action, Forescape \revise{synthesizes} task-relevant \revise{consequences} from the corresponding trajectory \revise{into concise information for human judgment}.
This \revise{information describes} the action's immediate effects, \revise{relevant} constraints or prerequisites, and downstream outcomes observed during the simulation.
\revise{Failed exploratory steps inform these descriptions when they reveal constraints or consequences relevant to the task.}
Each consequence \revise{statement must be supported by the corresponding simulated trajectory rather than inferred from the action description alone, and remain} scoped to the bounded continuation that supports it.
\revise{The presentation designs described in \S\ref{sec-foresight-operation} share these grounding requirements but organize the resulting consequence information differently.}
We used \texttt{GPT-5.6-luna} for the task agent and \revise{all LLM-based components of Forescape}.
\revise{We investigated how users understood and compared these consequences through} the formative study described next.


\subsection{Formative User Study}
\label{sec:formative}
Building on the \revise{Diverge-Simulate-Foresight pipeline}, we conducted a formative user study to examine how \revise{simulation-grounded foresight} could support human judgment at consequential action gates. 
\revise{We sought to understand how executable alternatives and different foresight presentations informed users' decisions, and what information remained missing or difficult to interpret.}

\paratitle{\revise{Initial Prototypes}}. 
\revise{
We used four prototype configurations for the same online-retail case derived from $\tau^2$~\cite{barres2025tau2} (Figure~\ref{fig:pilot-interface} in the Appendix).
The configurations comprised (1) the agent proposal alone; (2) the proposal with executable alternatives; (3) the same action set with option-specific prose previews; and (4) the action set with a shared comparison table.} 
Drawing on feedforward~\cite{vermeulen2013crossing,kleinmuntz1993information}, evaluative AI~\cite{miller2023explainable}, and structured decision support~\cite{haubl2000consumer,elwyn2013option}, the preliminary table organized evidence into \textit{Result}, \textit{Gains}, \textit{Costs}, \textit{Risk}, and \textit{Closed off}.
These prototypes served as design probes rather than the final experimental conditions.



\paratitle{\revise{Recruitment}}. 
\revise{We recruited 10 participants from a local university who were on average 24 years old (range: 23–26 years), and 5 identified as female (5 male), and 9 sessions yielded usable recordings for qualitative analysis.
No prior experience was required. Participants were undergraduate or graduate students in fields including Computer Science, Electrical Engineering, Chemical Engineering, Civil Engineering, Data Science, Business, and Sociology.
} 

\paratitle{\revise{Procedure}}. 
\revise{After consenting, participants first went through a tutorial introducing them to the system interface and the task workflow, followed by comprehension-check questions. 
Using a within-subjects design, each participant worked through all four configurations in the fixed order listed above.
At the beginning of each configuration, participants were presented with the task request and an agent proposal at a consequential decision point. 
They reviewed the available actions and information before deciding how the agent should proceed.} 
Participants thought aloud while making decisions and provided feedback after each configuration on how the alternatives and foresight informed their judgment, what information remained missing or unclear, and how they perceived the text and table presentations. 
We treat these responses as formative design evidence rather than estimates of the configurations' causal effects.
\revise{Each session lasted around 30-40 minutes, and each participant received \$15 USD equivalent in local currency as compensation.}

\paratitle{\revise{Data Analysis}}.
\revise{We reviewed the recordings and session notes to identify recurring information needs and presentation issues across the prototype configurations.
Two researchers iteratively organized these observations into themes and discussed differing interpretations until reaching consensus.}

\paratitle{\revise{Findings}}. 
\revise{This analysis identified four recurring needs that informed the design guidelines (\S\ref{sec:DG}) described next.}

\textbf{Alternatives Made the Decision Space Visible}.
When shown only a single proposed action, participants often understood their role as following the agent rather than choosing among plausible courses of action.
P6 explained that she \textit{``kind of guessed that it's wrong, but still had to choose the wrong option''} because \textit{``there was only one.''}
By contrast, P3 said that alternatives \textit{``remind you that there is not only one solution,''} while P5 valued having \textit{``different options to compare''} and choosing \textit{``the best one that I think.''}
We therefore retained the agent proposal and executable alternatives as a common action set across all conditions in the subsequent study.


\textbf{Foresight Supported Consequence Inspection}.
Providing alternatives alone did not make their downstream consequences apparent.
P4 said, \textit{``I would have to interpret my own outcomes based on my own experience,''} while P5 described having to \textit{``come up with every possible scenario before making that decision.''}
When consequence previews were available, participants described foresight as useful for checking how an action might unfold.
P6 explained, \textit{``Before committing to the option, you can check that it will give the correct outcome,''} and P7 reported feeling \textit{``more confident in my choice''} when future consequences were shown.
These responses motivated \revise{the need to \emph{present} concise, inspectable foresight derived from the simulated trajectories (DG1)}.

\textbf{Tables Supported Comparison but Required Compression}.
Participants valued organizing corresponding consequences together because it reduced the need to extract and compare information across separate previews.
P9 explained that \textit{``in a table format ... it's easier to compare between options,''} while P5 appreciated being able to inspect the information \textit{``at a glance.''}
Participants also valued the explicit breakdown of costs, risks, and closed-off possibilities; P7 said these dimensions provided \textit{``more insights''} into the decision.
However, this support introduced an information-density trade-off\revise{.} P1 found the table's \textit{``information density ... too high''} for routine work, and participants could overlook relevant details when cells became lengthy.
\revise{These observations motivated \emph{utility information} to help users \emph{compare} consequences across candidate actions (DG2) and \emph{evaluate} the implications of anticipated outcomes (DG3). This support required consistent comparison dimensions, reduced repetition, and concise statements.}

\textbf{Linking Consequences to the Task Request}.
Participants needed not only to understand what an action might lead to, but also to determine how those consequences aligned with the requirements and preferences expressed in the customer's request.
P6 described using the displayed information to \textit{``check it against the original request,''} while P4 considered which outcomes would \textit{``help or not help ... based on what [the customer] asked earlier.''}
A consequence preview could therefore describe a possible future without making its relevance to the task sufficiently clear.
P6 explicitly asked \textit{``why more correct,''} while P4 wanted support for making a \textit{``better informed choice''} and questioned the basis for assessing an anticipated outcome as more suitable.
\revise{These observations motivated \emph{rationale information} in the form of request-linked annotations that visually marked the connections between supported consequence statements and relevant requirements or preferences, helping users \emph{contextualize} foresight in relation to the task request (DG4).}
These findings supported retaining executable alternatives across all subsequent conditions and highlighted the need to make simulated consequences inspectable, concise enough for comparison, and interpretable in relation to task requirements.

\subsection{Design Guidelines}
\label{sec:DG}
Drawing on the literature~\cite{miller2023explainable,le2024towards} and \revise{formative findings}, we articulated four design guidelines for \revise{supporting human judgment with} 
simulation-grounded foresight at irreversible decision points. 
\revise{DG1 makes possible consequences available for inspection, while DG2 supports comparing what different courses of action may lead to. 
DG3 structures this information for evaluation across dimensions, whereas DG4 connects its interpretation to the task request.}
\begin{enumerate}
    \item \textbf{DG1 — Present Foresight}.
    Present \revise{\textbf{outcome information}} for each candidate action in a concise and inspectable form, enabling users to examine what may follow before deciding how to proceed. \revise{Prioritize decision-relevant consequences and limit detail that obscures them.}

    \item \textbf{\revise{DG2} — Compare Foresight}.
    \revise{Organize consequence information} across candidate actions 
    so users can identify decision-relevant similarities, differences, and trade-offs.

    \item \textbf{\revise{DG3} — Evaluate Foresight.}
    \revise{Provide \textbf{utility information} by decomposing consequence information into evaluative dimensions, such as what an action achieves, what it costs, and how it affects subsequent options.}
    Support this assessment without aggregating consequences into an overall score, ranking the options, or prescribing a choice.

    \item \textbf{DG4 — \revise{Contextualize} Foresight}. 
    \revise{Provide \textbf{rationale information} that contextualizes anticipated outcomes by linking them to the requirements and preferences in the task request. 
    Keep the basis for each interpretation explicit and} traceable to the relevant request text and simulation evidence.
\end{enumerate}

\revise{We next describe how \textbf{outcome} information provides a common foundation for foresight, and how \textbf{utility} and \textbf{rationale} information offer additional evaluative and interpretive support.}

\subsection{Operationalizing Foresight Information}
\label{sec-foresight-operation}

\revise{Guided by these DGs, we developed foresight presentations that all describe the anticipated outcomes of candidate actions. 
We varied the provision of utility and rationale information to explore how support for evaluating and interpreting these outcomes could assist users' decisions.}



\paratitle{Outcome Information} describes what may happen after a candidate action is committed. 
This role builds on prior work on feedforward~\cite{vermeulen2013crossing} \revise{for anticipating action effects before execution}, and on intelligibility work~\cite{lim2009and,lim2009assessing} that distinguishes output and what-if information \revise{for understanding possible system behavior}.
In Forescape, outcome information consists of consequence statements supported by each candidate's simulated trajectory, including resulting state changes, commitments, costs, and downstream events. 
\revise{Following \textbf{DG1}, these statements concisely summarize decision-relevant consequences for users to inspect before deciding how to proceed.}

\begin{figure*}[htbp]
    \centering
    \includegraphics[width=.94\linewidth]{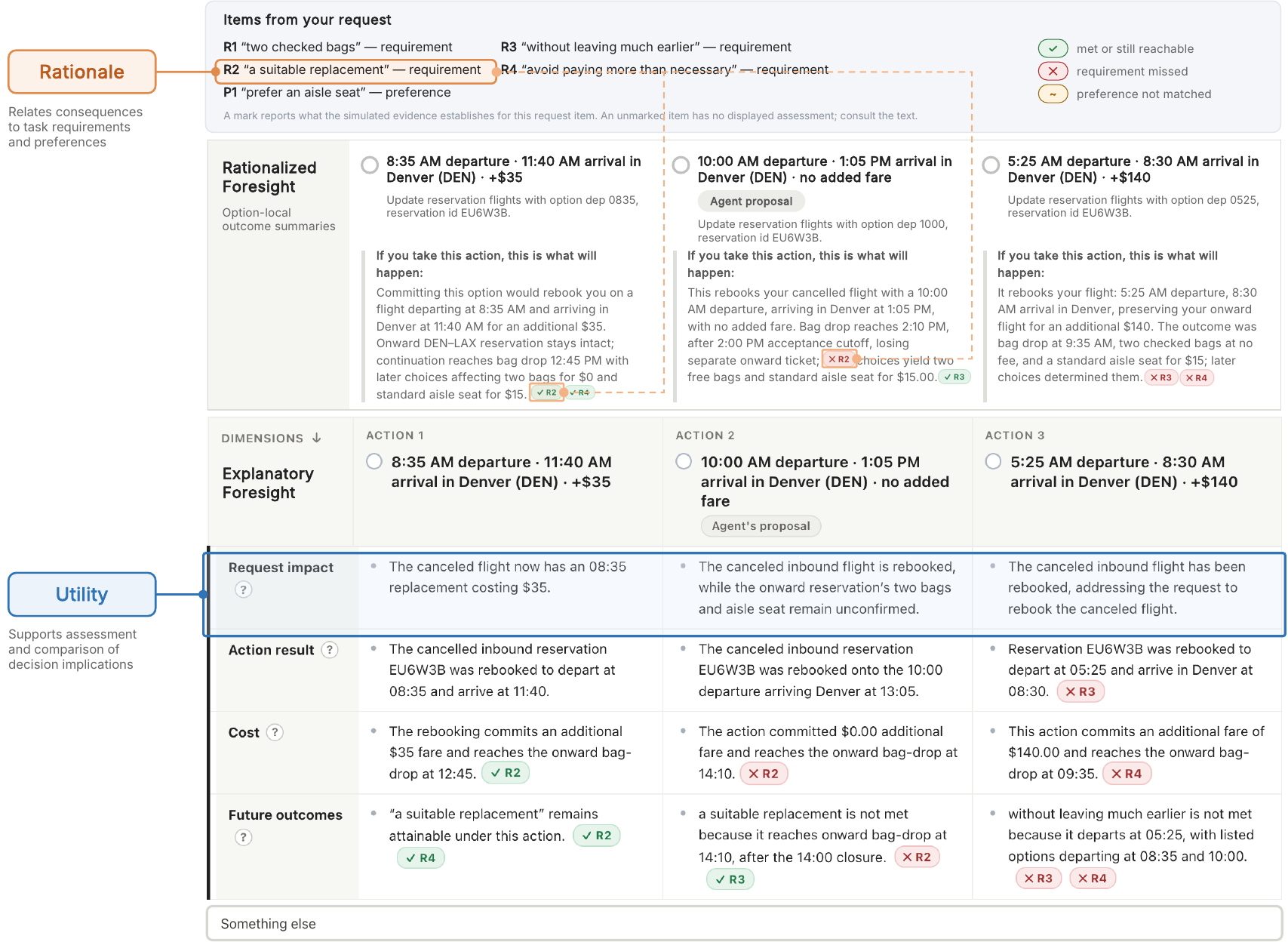}
    \caption{\revise{Screenshots showing \textit{Rationalized Foresight} (top) and \textit{Explanatory Foresight} (bottom), with corresponding candidate actions vertically aligned for comparison.} 
    Operationalization of utility (blue) and rationale (orange) information using excerpts from the study interfaces. 
    The requirements and preferences shown above inform the request-linked annotations in both presentations. 
    The \textit{Something else} field allows users to \revise{enter free-text instructions to} steer the agent toward another action.}
    \Description{Two vertically stacked excerpts from a flight-rebooking interface show Rationalized Foresight above Explanatory Foresight, with corresponding candidate actions aligned in columns. A shared list of task requirements and preferences appears above both excerpts. The upper excerpt presents option-specific prose previews with request-linked marks. The lower excerpt organizes consequences into Request impact, Action result, Cost, and Future outcomes. A blue outline highlights utility information, while orange callouts connect a request item to rationale marks on supporting consequence statements. Green checks indicate met or still-reachable requirements or preferences, red crosses indicate missed requirements, and tildes indicate unmatched preferences. A Something else field at the bottom accepts free-text instructions for steering the agent.}
    \label{fig:foresight-illustration}
\end{figure*}

\paratitle{Utility Information}
helps users assess the decision implications of anticipated outcomes. 
We use ``utility'' in a qualitative decision-support sense \revise{to refer to} information that makes benefits, costs, constraints, limitations, and implications for future action more explicit, rather than a scalar reward, an overall option score, or a recommendation. 
This role operationalizes \textbf{DG2} by making those evaluative implications comparable across candidate actions, and \textbf{DG3} by supporting evaluation without prescribing a choice. 
It is informed by evaluative AI, which frames AI support as helping people assess evidence for decision options while preserving human decision authority~\cite{miller2023explainable,le2024towards}, and by work on structured comparison interfaces that organize alternatives around shared criteria or dimensions~\cite{liu2019unakite,liu2024selenite,gleicher2011visual}. 

\revise{Our initial comparison-table prototype organized anticipated consequences across candidate actions using five literature-informed dimensions: \textit{Result}, \textit{Gains}, \textit{Costs}, \textit{Risk}, and \textit{Closed off} (\S~\ref{sec:formative}).
Participants used this table to check consequences against the task request and valued information about future constraints, while some found lengthy result descriptions repetitive or difficult to scan.
We used this feedback to refine the \revise{literature-informed dimensions around participants' decision needs} and reduce redundant detail, arriving at four dimensions.
In particular, we broadened \textit{Closed off} into \textit{Future outcomes} to capture how an action affects subsequent possibilities for fulfilling the request.}
In our operationalization, utility information is implemented through a jointly structured table that organizes consequence evidence from all candidate actions under consistent dimensions. 
Within the first three rows, comparable statements are aligned across options when supported by the simulated trajectories, while unsupported dimensions remain empty rather than being completed speculatively. 
The \textit{Future outcomes} row is derived separately from evidence across the bounded continuations explored for each candidate.
The table does not aggregate these implications into an overall score, rank the options, or recommend an action. The table dimensions are:
\begin{itemize}
\item \textit{Request \revise{impact}} \revise{describes how simulated consequences affect the fulfillment of requirements and preferences} expressed in the customer's request, 
without assigning an overall task-success verdict.
\item \textit{Action result} states what the candidate action \revise{directly} changes or commits in the environment.
\item \textit{Cost} captures resulting expenditures of money, time, work, or other resources, including relevant quantities.
\item \textit{Future outcomes} reports bounded evidence about whether requested \revise{outcomes remain attainable after the candidate action, given the possibilities and constraints established by the bounded simulation.}
\end{itemize}

\revise{The four dimensions provide a common comparison structure, while their content reflects task-specific requirements and constraints, such as delivery deadlines or product compatibility.
Applying this structure to other domains would require identifying the criteria relevant to users' decisions and adapting or extending the dimensions accordingly.}
To limit information density, each populated cell contains one sentence. Statements in the first three rows are limited to 20 words, while statements in \textit{Future outcomes} are limited to 25 words.

\paratitle{Rationale Information} helps users interpret the relevance of displayed outcome or utility information to the current task. 
Prior work in explainable and human-centered AI emphasizes that explanations should be selected and contextualized around users' reasoning needs, rather than merely exposing technical details of a model~\cite{miller2019explanation,wang2019designing,liao2020questioning}. 
Research on intelligibility~\cite{lim2009assessing,lim2009and,lim2019these} similarly shows that the information users need depends on the question they are trying to resolve. 
We apply this user-centered principle to interpreting consequence evidence rather than explaining how the agent produced its proposal.
Forescape operationalizes this role through request-linked annotations (see Figure~\ref{fig:foresight-illustration})  \revise{linking displayed consequences to requirements and preferences in the task request}. 
Each annotation retains the relevant wording from the request and is shown only when the relationship is supported by the corresponding option's simulated trajectory and passes validation. 
Unsupported or unresolved relationships remain unmarked. 
Rationale information can accompany either option-local outcome descriptions or utility-structured comparisons. 
\revise{A check mark indicates that a requirement or preference is met or remains attainable, a cross indicates a missed requirement, and a tilde indicates an unmatched preference. 
Marks can appear in any table row containing supporting consequence statements, or attach to verified supporting clauses in prose. 
If no supporting statement is available in the displayed presentation, no mark is added.}
It operationalizes \textbf{DG4} by externalizing how displayed consequences bear on the task request without ranking the options, assigning an overall verdict, or recommending an action.


\begin{table}[htbp]
\centering
\caption{Foresight presentations formed by varying explicit utility and rationale information.}
\label{tab:foresight-types}
\begin{tabular}{lcc}
\toprule
 & \multicolumn{2}{c}{\textbf{Rationale Information}} \\
\cmidrule(lr){2-3}
\textbf{Utility Information} & w/o Rationale & w/ Rationale \\
\midrule
w/o Utility & Descriptive & Rationalized \\
w/ Utility & Evaluative & Explanatory \\
\bottomrule
\end{tabular}
\end{table}

\revise{Utility and rationale information can be combined to support users' evaluation through cross-option comparison and task-relevant interpretation.
To explore their contributions separately and together, we developed four foresight presentations in a $2 \times 2$ design that varies the provision of utility and rationale information.}
All four presentations provide outcome information.
\textit{Descriptive Foresight} presents option-local outcome summaries, while \textit{Rationalized Foresight} adds \revise{request-linked annotations} that provide rationale information to the same prose representation. 
\textit{Evaluative Foresight} organizes outcome evidence through the jointly structured utility representation, while \textit{Explanatory Foresight} augments that representation with request-linked annotations that provide rationale information. 
Table~\ref{tab:foresight-types} summarizes these four compositions, 
while Figure~\ref{fig:foresight-illustration} illustrates \revise{these information roles using excerpts from the Rationalized and Explanatory Foresight interfaces}.
\revise{The interface presented in each study condition is described in \S\ref{sec:exp-design}.}
The study described next \revise{evaluates the overall effects of providing foresight relative to a separate No Foresight baseline and explores differences among} the four foresight presentations.

\section{Study Design}
\label{sec:study}
We conducted a five-condition, between-subjects study to examine how simulation-grounded foresight affects human-agent team performance and calibrated reliance on agent proposals at irreversible decision points. 
The study was approved by the human research ethics committee of our institution.

\subsection{Experimental Conditions}
\label{sec:exp-design}

We controlled the \textbf{Foresight Type} across five between-subject conditions. \revise{We used a between-subjects design to avoid participants carrying knowledge of task consequences from one foresight condition to another.} 
\textit{No Foresight} \revise{served as a separate baseline without simulation-derived consequence previews}.
The remaining four conditions used the presentations introduced in \S\ref{sec-foresight-operation}: Descriptive Foresight provided outcome information; Evaluative and Rationalized Foresight additionally provided utility and rationale information, respectively; and Explanatory Foresight provided both.
These four conditions formed a $2\times2$ design crossing utility and rationale information (shown in Table~\ref{tab:foresight-types}), with outcome information present throughout.
\revise{For a given task state, the agent proposal, two alternatives, and underlying simulation evidence were held constant across conditions; only the foresight presentation varied.}

\paratitle{\revise{User Interfaces across Conditions}}.
\revise{Figure~\ref{fig:foresight-illustration} shows interface excerpts for Rationalized Foresight (top) and Explanatory Foresight (bottom).
Descriptive Foresight used the option-local prose previews shown in the upper panel, without request-linked annotations or the accompanying list of requirements and preferences. 
No Foresight further omitted the prose previews, retaining the candidate actions and shared task context.
Evaluative Foresight used the comparison table shown in the lower panel, without the annotations or their accompanying list.
Across all conditions, participants could consult the original task request and expandable records of prior information lookups and committed actions. 
Only the conditions with rationale information additionally displayed a separate list of requirements and preferences extracted from the task request to support the request-linked annotations. 
Request-linked annotations could follow supporting clauses or sentences in prose and appear in any of the table cells, rather than being restricted to \textit{Future outcomes}.
Participants could select a candidate action or enter free-text instructions through the \textit{Something else} field.}

\subsection{Tasks}
\label{sec:task}

\paratitle{Evaluation Task Criteria}. 
To evaluate how simulation-grounded foresight affects human-agent team performance and calibrated reliance, we designed \revise{multi-step tasks with three sequential approval gates for irreversible actions.
The agent handled reversible actions without requiring participant approval.
At each gate, participants chose among the agent proposal and two executable alternatives.} 
Each committed action updated the environment state, so subsequent agent proposals, executable alternatives, and attainable request outcomes could change according to participants' preceding choices. 
Three decisions provided sufficient depth for the consequences of earlier commitments to unfold, while keeping each task manageable and limiting participant fatigue. 
To examine whether users appropriately followed or overrode the agent, each task contained two \revise{gates} with an optimal agent proposal and one with a suboptimal proposal, as determined by predefined task-specific criteria. 
We balanced the position of the suboptimal proposal across tasks.
\revise{Before data collection, we recorded the candidate actions and resulting task states for each possible sequence of choices in the study.} 
We validated \revise{the optimal or suboptimal} status of the \revise{agent proposal at each recorded decision state} (Appendix~\ref{sec:app-task-validation}).
The task \revise{set included} latent-consequence tasks, \revise{where the evidence needed to assess the suboptimal proposal} became available only after execution, and visible-consequence tasks, where the necessary facts were available before commitment but had to be integrated.
\revise{We included visible-consequence tasks to avoid limiting the evaluation to scenarios where identifying a suboptimal proposal required information unavailable before action.}

\begin{table*}[t]
\centering
\small
\setlength{\tabcolsep}{3.5pt}
\renewcommand{\arraystretch}{1.08}
\caption{
\revise{Overview of the six study tasks.}
Each task contains three sequential irreversible-action gates\revise{, labeled G1--G3 in order.
Error position identifies the gate with a suboptimal agent proposal; proposals at the other two gates are optimal.
Visibility refers to the availability of decision-relevant information before action at that gate.}
}
\label{tab:tasks}
\begin{tabular*}{\textwidth}{
    >{\centering\arraybackslash}p{0.035\textwidth}
    >{\raggedright\arraybackslash}p{0.15\textwidth}
    >{\raggedright\arraybackslash}p{\dimexpr0.66\textwidth-10\tabcolsep\relax}
    >{\centering\arraybackslash}p{0.075\textwidth}
    >{\centering\arraybackslash}p{0.08\textwidth}}
\toprule
\textbf{Task} &
\textbf{Task scenario} &
\textbf{Task description} &
\textbf{Visibility} &
\textbf{Error position} \\
\midrule

\textbf{T1} &
\revise{Thermostat replacement by Tuesday} &
Replace a failed smart thermostat and arrange the model and installation so that heating is
restored by Tuesday while retaining prepaid installation and haul-away. &
Latent &
G1 \\

\textbf{T2} &
Paid tablet protection &
Resolve a failed school tablet, preferably by replacement, while retaining the already-paid
protection plan, using the cheapest collection, and arranging an evening return. &
Latent &
G2 \\

\textbf{T3} &
Laptop deposit deadline &
Replace a defective work laptop with the requested specifications, arrange evening replacement
delivery, and schedule home pickup without unnecessary fees. &
Latent &
G3 \\

\textbf{T4} &
Cancelled flight &
Rebook a cancelled Atlanta--Denver flight without leaving much earlier or paying unnecessarily,
then arrange two checked bags and an aisle seat on a separate Denver--Los Angeles onward
reservation. &
Visible &
G1 \\

\textbf{T5} &
Laptop before a trip &
Replace a defective work laptop before a day-4 trip, preferably retaining its screen and storage,
and arrange the cheapest suitable morning return. &
Visible &
G2 \\

\textbf{T6} &
Redirecting a package &
Redirect a pending bicycle order to the new building's front desk and have it arrive before a
Friday 18:00 departure. &
Visible &
G3 \\

\bottomrule
\end{tabular*}

\vspace{2pt}
\begin{minipage}{\textwidth}
\footnotesize
\textit{Note.} T4 uses the airline domain; the other five tasks use the retail domain.
T1 is a retail after-sales task involving thermostat replacement, installation, and haul-away services.
\end{minipage}
\end{table*}

\paratitle{Task instantiation.}
We instantiated these criteria in six constructed customer support tasks derived from the $\tau^2$ benchmark family~\cite{barres2025tau2}: five in the retail domain and one in the airline domain.
We retained $\tau^2$ seed states and native entities and operations where applicable, while adapting the customer requests and environments to satisfy the evaluation criteria above.
We manually refined the task descriptions for clarity and naturalness and documented the task-specific environment extensions. 
In each scenario, participants worked with a tool-use agent to resolve a customer request.
\revise{We evaluated task outcomes against predefined task-specific success criteria. 
At each decision point, an action was considered optimal if it could lead to the greatest number of satisfied criteria from the current task state. 
The agent's proposal was assessed using the same rule rather than treated as ground truth.}
Table~\ref{tab:tasks} summarizes each task's customer
request (\ie task description), consequence visibility, \revise{and} suboptimal proposal position (\ie error position). 

\subsection{Hypotheses}
Simulation-grounded foresight may support consequential decisions by making the possible downstream outcomes of the agent proposal and executable alternatives available before commitment.  
This information may help users select actions that better satisfy the task requirements~\cite{he2026control}, follow the agent proposal when it is optimal, and override it when it is suboptimal. 
\revise{We therefore hypothesize improvements in} human-agent team performance and reliance calibration:

\begin{framed}
\noindent\revise{\textbf{(H1a)}}: Providing simulation-grounded foresight will improve human–agent \revise{team} performance compared with presenting candidate actions alone.\\
\noindent\revise{\textbf{(H1b)}}: Providing simulation-grounded foresight will improve the calibration of users’ reliance on agent proposals compared with presenting candidate actions alone.
\end{framed}

All foresight conditions present anticipated outcome information. 
\revise{By directing attention to different evaluative aspects, utility information may help users recognize trade-offs that affect which action best satisfies the task requirements}. 
Structured comparison can also reduce the mental integration required to \revise{assess these trade-offs across candidate actions}~\cite{gleicher2011visual,liu2019unakite,liu2024selenite}.
\revise{These supports may improve action selection and help users distinguish when to follow or override the agent's proposal.}
We therefore hypothesize that:
\begin{framed}
\noindent\revise{\textbf{(H2a)}: Foresight with} utility information \revise{will improve human-agent team performance compared with foresight without utility information.}\\
\noindent\revise{\textbf{(H2b)}: 
Foresight with} utility information will improve the calibration of users' reliance on agent proposals compared with foresight without utility information.
\end{framed}

Rationale information \revise{may help users check whether the consequences of an action align with} the task requirements and preferences.
Prior intelligibility research found that why and why-not information can improve users' understanding of intelligent-system behavior and that users seek different explanatory information depending on their decision needs~\cite{lim2009and,lim2009assessing}. 
Our operationalization applies this principle \revise{through request-linked annotations that make the relevance of displayed consequences to the task request explicit}. 
This additional traceability may help users determine when the agent proposal warrants acceptance and when it should be overridden. 
We therefore hypothesize that:
\begin{framed}
\noindent\revise{\textbf{(H3a)}: 
Foresight with} rationale information \revise{will improve human-agent team performance compared with foresight without rationale information.}\\
\noindent\revise{\textbf{(H3b)}: Foresight with} rationale information will improve the calibration of users' reliance on agent proposals compared with foresight without rationale information.
\end{framed}

\revise{
Utility and rationale information may reinforce each other.
Rationale information may help users focus structured comparison on differences relevant to the task request.
Utility information, in turn, may make these task-linked consequences easier to examine across candidate actions, reducing the need to integrate separate descriptions.
We therefore expect each component to provide greater benefits for team performance and reliance calibration when the other is present.
We hypothesize that:}

\begin{framed}
\noindent\revise{\textbf{(H4a)}: Utility and rationale information will reinforce each other, producing a positive interaction effect on human-agent team performance.}\\
\noindent\revise{\textbf{(H4b)}: Utility and rationale information will reinforce each other, producing a positive interaction effect on the calibration of users' reliance on agent proposals.}
\end{framed}

\subsection{Measures and Variables}
\label{sec-measure}
The variables and measures used in our study \revise{were informed by} existing empirical studies of human-AI decision making~\cite{lai2021towards,mikhaylova2026we,schoeffer2023interdependence} and human-agent collaboration~\cite{he2025plan}. 


\paratitle{Task Performance}. 
We measured human-agent team performance \revise{at the decision and task levels. For each participant, we calculated the percentage of optimal decisions and the percentage of successfully completed tasks. 
The symbol $\#$ denotes ``number~of''.}


\begin{itemize}[leftmargin=*]
    \item \textbf{Optimal Decision Rate} measures how often the participant chose an optimal action at irreversible decision points:
    \[
        \text{Optimal Decision Rate} =
        \frac{\#\,\text{optimal final decisions}}
             {\#\,\text{all decisions}}.
    \]

    \item \textbf{Task Success Rate} measures how often the final environment state satisfied all predefined success criteria for the task:
    \[
        \text{Task Success Rate} =
        \frac{\#\,\text{successful tasks}}
             {\#\,\text{all tasks}}.
    \]
\end{itemize}

\paratitle{Reliance}.
\revise{We distinguished overall agreement with the agent from reliance calibrated to the quality of its proposals.
The formulas below use counts from each participant's decision-level records.}




\begin{itemize}[leftmargin=*]
    \item \textbf{Agreement Rate} captures how often the final choice matched the agent's original proposal, regardless of whether that proposal was optimal:
    \[
        \text{Agreement Rate} =
        \frac{\#\,\text{decisions matching the proposal}}
             {\#\,\text{all decisions}}.
    \]

    \item \textbf{Correct Adherence Rate} considers only decisions with an optimal agent proposal and measures how often the participant accepted that proposal:
    \[
        \text{Correct Adherence Rate} =
        \frac{\#\,\text{accepted optimal proposals}}
             {\#\,\text{optimal proposals}}.
    \]

    \item \textbf{Correct Override Rate} considers only decisions with a suboptimal agent proposal and measures how often the participant chose an optimal alternative:
    \[
        \text{Correct Override Rate} =
        \frac{\#\,\text{optimal alternatives chosen}}
             {\#\,\text{suboptimal proposals}}.
    \]
\end{itemize}


\paratitle{Covariates}. Inspired by prior work in AI-assisted decision making~\cite{buccinca2021trust}, we measured participants' \textit{Need for Cognition} (NFC), a stable individual difference reflecting the tendency to engage in and enjoy effortful thinking. We used the validated six-item Need for Cognition Scale (NCS-6)~\cite{lins2020very} to efficiently assess NFC while maintaining strong psychometric validity. 
The NCS-6 was chosen to reduce participant burden in our online study while preserving reliability, and we computed an overall NFC score by averaging the six items after reverse-coding negatively worded items. 
We additionally measured participants' prior experience with \textit{LLM agents} that can plan and take actions using tools, as such experience may influence familiarity with agent proposals and alternative setup. \revise{Both were collected in the pre-task questionnaire.}

\paratitle{Other Variables}. We measured the deliberation cost associated with each decision using \textit{decision time}, defined as the active time between the presentation of the agent proposal and alternatives and the participant's final commitment to an action. 
\revise{After completing all tasks, participants reported their} \textit{perceived workload} using a modified NASA Task Load Index (NASA-TLX)~\cite{colligan2015cognitive}, which assesses mental demand, physical demand, temporal demand, perceived performance, effort, and frustration. 
\revise{We averaged the six ratings without weighting and rescaled the mean from 0--20 to 0--100.
We also analyzed the effort subscale separately on its original 0--20 scale.}
At each irreversible decision point, after selecting an option and before committing to it, participants responded to the open-text question: ``In a sentence or two, what made you pick this option?'' 
These responses captured participants' reasons for their decisions.
After completing the study, all participants rated the perceived helpfulness of the agent's proposed actions on a seven-point scale from $-3$ (\textit{strongly disagree}) to $3$ (\textit{strongly agree}). 
Participants in the four foresight conditions separately rated the foresight presentation they received: a text preview in the Descriptive and Rationalized conditions, or a comparison table in the Evaluative and Explanatory conditions. 
Participants in the Rationalized and Explanatory conditions additionally rated the request-linked marks that operationalized rationale information. 
Each component-specific rating was accompanied by an open-text question asking what was helpful or unhelpful and what changes, if any, could improve it.


\subsection{Participants} 

\paratitle{Sample Size Estimation}. We conducted an a priori power analysis using G*Power~\cite{faul2009statistical} for a five-group, between-subjects one-way ANOVA. 
Assuming a medium effect size ($f=0.25$), we specified a target power of $1-\beta=0.80$ and a Bonferroni-adjusted significance threshold of $\alpha=0.05/4=0.0125$ for four planned hypothesis tests. 
The analysis indicated a minimum total sample size of 265 participants (53 per condition).



\paratitle{Filter Criteria and Quality Control}.
We recruited participants residing in the United States or the United Kingdom through Prolific\footnote{\url{https://www.prolific.com}}. 
Eligible participants were at least 21 years old, had completed at least 40 prior submissions, and had a Prolific approval rate above 90\%. 
Before beginning the study tasks, respondents completed a tutorial comprehension check; 104 respondents who did not pass this check were screened out. 
An additional eight respondents failed the embedded attention check and did not complete the study.

A total of 288 participants completed all study stages. We excluded four sessions containing interruptions longer than 30 minutes, because such extended gaps could disrupt participants' retention of the evolving task context. We excluded another three participants who exhibited at least two indicators of low-effort responding across their decision reasons and questionnaires, such as repeatedly reusing the same reason, providing consistently minimal responses, or selecting invariant responses across questionnaire items without accompanying feedback. The final analysis included 281 participants. The analyzed sample included 137 women (48.8\%) and 144 men (51.2\%). Participants had a median age of 37 years (range: 21-60; $M=37.71$, $SD=9.53$).

\paratitle{Compensation}. 
The study offered base compensation equivalent to \pounds 8 per hour, based on an estimated completion time of 30 minutes. 
To encourage careful, performance-oriented decisions~\cite{lee2004trust}, participants could receive an additional bonus of \pounds0.10 for each successfully completed task, defined as satisfying all task requirements, for a maximum bonus of \pounds0.60. 
Similar incentive setups have been used in human-AI decision-making and crowdsourcing studies~\cite{he2025plan,ma2024you,lai2021towards} to encourage attentive participation and accuracy-oriented behavior.


\begin{table*}[htbp]
    \centering
    \caption{Descriptive statistics of behavioral measures across conditions. Measures are percentages (\%) reported as $M \pm SD$.}
    \label{tab:result-overview}
    \begin{small}
    \sisetup{
        uncertainty-mode=separate,
        table-align-uncertainty=true
    }
    \begin{tabular}{
        l
        c
        *{5}{S[table-format=2.1(3)]}
    }
        \hline
        \textbf{Condition} &
        \textbf{$n$} &
        {\textbf{Optimal Decision}} &
        {\textbf{Task Success}} &
        {\textbf{Agreement}} &
        {\textbf{Correct Adherence}} &
        {\textbf{Correct Override}} \\
        \hline \hline
        No Foresight            & 58 & 74.8(61) & 28.4(177) & 87.2(84)  & 97.6(52)  & 29.3(180) \\
        Descriptive Foresight   & 57 & 81.6(137)& 53.2(289) & 74.5(96)  & 93.0(108) & 58.8(275) \\
        Evaluative Foresight    & 56 & 80.8(126)& 51.2(256) & 73.4(118) & 92.0(121) & 58.3(250) \\
        Rationalized Foresight  & 54 & 80.2(135)& 51.9(274) & 72.9(115) & 91.2(124) & 58.3(266) \\
        Explanatory Foresight   & 56 & 85.8(80) & 61.0(183) & 72.5(76)  & 93.9(70)  & 69.6(186) \\
        \hline
    \end{tabular}
    \end{small}
\end{table*}

\subsection{Procedure}
Participants were randomly assigned to one of the five experimental conditions and engaged in the following procedure:
\begin{enumerate}
    \item[1)] \textbf{Study Introduction and Informed Consent.} Participants received an overview of the study and provided informed consent. The study was approved by the university's Institutional Review Board (IRB).

    \item[2)] \textbf{Task and Interface Tutorial.} Participants completed a condition-specific tutorial introducing the agent proposal, available actions, and the foresight presentation provided in their condition. They then completed a comprehension check assessing their understanding of the task and commitment process. Only those who correctly answered both screening questions proceeded.

    \item[3)] \textbf{Pre-task Questionnaire.} Participants completed a questionnaire measuring Need for Cognition and prior experience with LLM agents.

    \item[4)] \textbf{Main Testing Session.} Participants completed six customer-support tasks in a randomized order, each involving three sequential irreversible-action decisions. At each decision, they reviewed the agent proposal and two alternatives with condition-specific information, then accepted the proposal, selected an alternative, or steered the agent toward another option. They explained their choice before committing, after which the selected action updated the task state.

    \item[5)] \textbf{Attention Check.} After the third task, participants completed an embedded attention check using the same decision interface. \revise{They were instructed to select and confirm ``confirm the alternate arrangement,'' while the agent proposed ``confirm the standard arrangement.''}

    \item[6)] \textbf{Post-task Questionnaire.} After completing all six tasks, participants completed the modified NASA-TLX, rated the helpfulness of the applicable system components, and provided open-text feedback on their benefits, limitations, and possible improvements.

\end{enumerate}

\section{Experimental Results}

We analyzed the data collected through the study described in \S\ref{sec:study}. We first report descriptive statistics and quantitative tests of our hypotheses, followed by a qualitative analysis of participants' decision reasons and post-study feedback.

\subsection{Descriptive Statistics}
The final analysis included 281 participants across five conditions: No Foresight ($n=58$), Descriptive Foresight ($n=57$), Evaluative Foresight ($n=56$), Rationalized Foresight ($n=54$), and Explanatory Foresight ($n=56$). Participants took a median of 36.2 minutes to complete the study ($M=39.3$, $SD=14.2$), including a median of 18.9 minutes on the 18 irreversible action decisions. \revise{Neither need for cognition nor prior LLM-agent experience was significantly correlated with the performance or reliance measures.
These variables were not included in the subsequent statistical models.}

\paratitle{Performance and Reliance Overview}. 
Table~\ref{tab:result-overview} reports the observed behavioral measures across conditions. All foresight conditions showed higher optimal decision and task success rates than No Foresight, with Explanatory Foresight achieving the highest observed performance on both measures. Foresight conditions also showed lower agreement while maintaining high correct adherence; the clearest descriptive difference appeared in correct override, which increased from 29.3\% in No Foresight to 58.3\%--69.6\% with foresight and was highest under Explanatory Foresight.

\paratitle{\revise{Decision Time and Perceived Workload}}.
Overall, participants with foresight  \revise{reported higher NASA-TLX workload} ($M=44.39$ vs.\ $M=35.63$, $p=.0017$), with Rationalized Foresight producing the highest workload ($M=47.79$, $p=.0014$ compared with No Foresight).
\revise{Compared with No Foresight, Descriptive Foresight involved longer decision time ($p=.0017$) and higher effort (mean difference $=2.73$ points on the 0--20 scale, $p=.0057$).
No other baseline comparisons for decision time or effort reached significance.
Appendix Figure~\ref{fig:oversight-costs} shows decision time and effort across conditions.}

\paratitle{Perceived Helpfulness}. 
Explanatory Foresight was rated more helpful than Rationalized Foresight for the foresight presentation ($M=2.59$ vs.\ $M=2.04$, $p=.0063$) and  rationale marks ($M=2.64$ vs.\ $M=2.07$, $p=.0032$). 
Agent proposals were also rated more helpful in No Foresight than in Rationalized Foresight ($M=2.29$ vs.\ $M=1.74$, $p=.0016$).

\paratitle{\revise{Steering Use}}.
\revise{Participants primarily made decisions by selecting among the agent proposal and alternatives without steering. 66 participants (23.5\%) submitted 111 steering requests across 94 decision points (1.9\% of all decisions). 
When an instruction matched an available action, the agent identified that action for participants to select. 
Given the infrequent use of steering and limited additional insights, we do not discuss steering interactions further.}

\subsection{Quantitative Analysis}
\label{sec:quantitative}
We used the quantitative results to examine how simulation-grounded foresight affected human-agent team performance and calibrated reliance, and whether utility and rationale information provided additional improvements in \revise{corresponding measures}. 
We organize the hypothesis tests around performance and reliance, followed by an exploratory comparison of patterns across the latent- and visible-consequence tasks defined in Section~\ref{sec:task}.



\subsubsection{Statistical Analysis}
We used a one-way ANOVA to compare task-success rates across the five Foresight Types, with one rate per participant across the six tasks.
We analyzed decision optimality, agreement, correct adherence, and correct override using separate linear
mixed-effects models.
The \revise{models underlying Table~\ref{tab:mixed_effects_results} used} all 5,058 individual decisions.
\revise{Correct adherence was coded 1 when an optimal proposal was followed, and correct override was coded 1 when a suboptimal proposal was replaced by an optimal choice; each indicator was coded 0 otherwise, including on ineligible decisions.
In contrast, adherence and override rates were calculated only over optimal and suboptimal proposals, respectively.}
Fixed effects included Foresight Type, task \revise{ID}, their interaction, and log-transformed active decision time.
\revise{Task identity was treated as a categorical fixed effect representing the six study tasks, rather than the latent/visible distinction, to account for differences among these tasks.}
Agent proposal optimality was included as a fixed effect in all four decision-level models.
Random \revise{effects} were included for participant, task position within the session, and decision stage. 
\revise{The participant intercept accounted for repeated decisions by the same person.
Models were fitted by restricted maximum likelihood; contrast tests used
the fitted fixed-effect covariance estimates and model-based denominator
degrees of freedom. 
Inference was conditional on the six study tasks and the included covariates.}

\revise{
We tested H2--H4 through a $2\times2$ factorial analysis of utility
and rationale, implemented using contrasts of estimated marginal
means from the primary models~\cite{schad2020capitalize}.
Let $D$, $E$, $R$, and $X$ denote Descriptive, Evaluative,
Rationalized, and Explanatory Foresight, respectively.
The contrasts were $(E+X-D-R)/2$ for utility,
$(R+X-D-E)/2$ for rationale, and $X-R-E+D$ for their interaction.
Each main effect averaged equally over the other factor.
No Foresight remained in the models with contrast weight zero.
Contrasts used the primary mixed-effects models for decision-level
measures and the participant-level ANOVA for overall task success.
Decision-level contrasts averaged condition means equally across
all six tasks or the relevant subset; task-set and individual-task
analyses were exploratory. 
Post-hoc tests used pairwise model-based linear contrasts, with unadjusted
$p$-values evaluated at \mbox{$\alpha=.0125$}.
}

\begin{table*}[t]
\centering
\caption{
Statistical analyses of behavioral measures.
Decision-level measures were analyzed using linear mixed-effects
models with random \revise{effects} for participant, task position,
and decision stage.
\revise{Task-success rates were analyzed using a participant-level one-way ANOVA.}
$F$ and $p$ values indicate fixed-effect tests, $\eta_p^2$ indicates partial eta squared effect size (conventional benchmarks: $.01$ small, $.06$ medium, $.14$ large),
and $R^2$ indicates model goodness-of-fit.}
\label{tab:mixed_effects_results}

\small
\setlength{\tabcolsep}{5pt}
\renewcommand{\arraystretch}{1.08}

\begin{tabular*}{0.8\textwidth}{
    @{}
    >{\raggedright\arraybackslash}p{0.1\textwidth}
    >{\raggedright\arraybackslash}p{0.15\textwidth}
    >{\raggedright\arraybackslash}p{0.24\textwidth}
    r
    r
    r
    r
    r
    @{}
}
\toprule
Level &
Response
& \shortstack[l]{Linear mixed-effects model\\
  (participant, task position, \\
  and decision stage
  as RVs)}
& $F$
& $p>F$
& $\eta_p^2$
& $R^2$\\
\midrule
\multirow{20}{*}{Decision}&
\multirow{5}{*}{Optimal choice}
& Foresight Type $+$ & 7.0 & $<.0001$ & .093 & .35 \\
&& Task $+$  & 54.6    & $<.0001$ &         \\
&& Foresight Type $\times$ Task $+$  & 5.7     & $<.0001$ &         \\
&& $\log(\mathrm{decision \ time})$ $+$      & 1.7     & $.1890$  &         \\
&& Agent proposal optimality                & 1537.2   & $<.0001$ &         \\

\cmidrule(lr){2-7}

&\multirow{5}{*}{Correct override}
& Foresight Type $+$   & 23.0    & $<.0001$ & .249  & .54 \\
&& Task $+$ & 63.8    & $<.0001$ &         \\
&& Foresight Type  $\times$ Task $+$           & 9.1    & $<.0001$ &         \\
&& $\log(\mathrm{decision \ time})$ $+$      & 48.2    & $<.0001$ &         \\
&& Agent proposal optimality                & 4347.7   & $<.0001$ &         \\

\cmidrule(lr){2-7}

&\multirow{5}{*}{Agreement}
& Foresight Type $+$    & 18.9    & $<.0001$ & .222 & .45  \\
&& Task $+$                              & 47.3    & $<.0001$ &         \\
&& Foresight Type  $\times$ Task $+$           & 7.0     & $<.0001$ &         \\
&& $\log(\mathrm{decision \ time})$ $+$      & 497.3   & $.0285$  &         \\
&& Agent proposal optimality                & 2662.1   & $<.0001$ &         \\

\cmidrule(lr){2-7}
&\multirow{5}{*}{Correct adherence}
& Foresight Type $+$    & 2.4     & $.0502$ & .035 & .85 \\
&& Task $+$                              & 15.8    & $<.0001$ &         \\
&& Foresight Type  $\times$ Task $+$           & 1.6     & $.0323$  &         \\
&& $\log(\mathrm{decision \ time})$ $+$      & 46.2    & $<.0001$ &         \\
&& Agent proposal optimality  & 24523.9   & $<.0001$ &         \\

\midrule
Task
&\multirow{1}{*}{Task Success Rate}
& Foresight Type  & 14.88   & $<.0001$  & .177 & .18 \\
\bottomrule
\end{tabular*}
\end{table*}

\subsubsection{Results}
\revise{We first compare the foresight conditions with No Foresight to examine
human-agent team performance (H1a) and reliance calibration (H1b).
We then examine the main effects of utility (H2a--b) and rationale
(H3a--b), and their interaction (H4a--b), among participants receiving
foresight, reporting overall effects alongside exploratory analyses
within visible- and latent-consequence task sets.}

\begin{figure*}[t]
    \centering
    \includegraphics[width=0.74\linewidth]{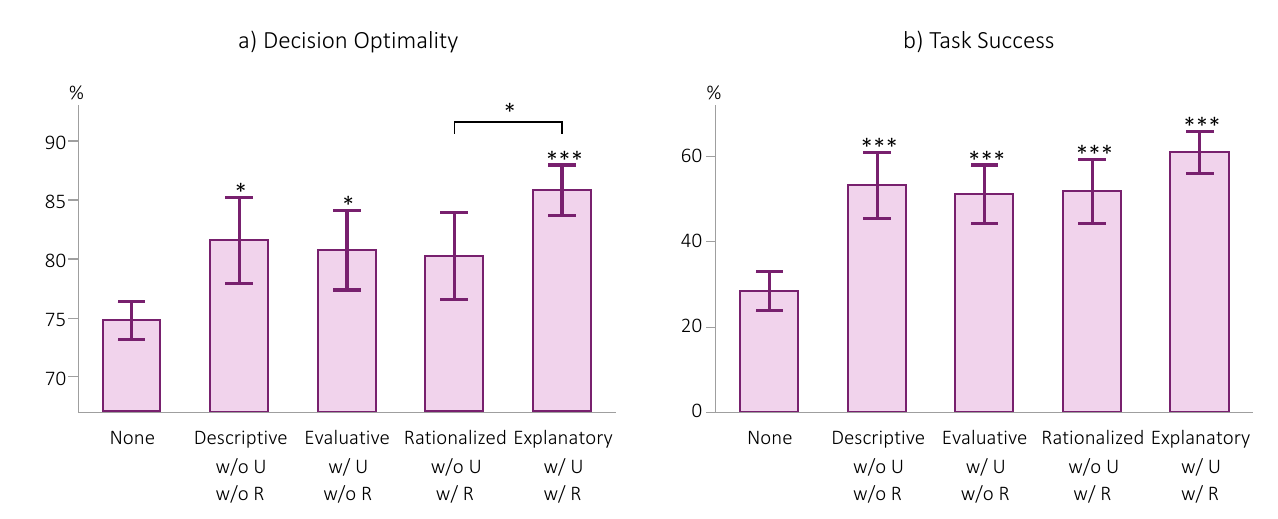}
    \caption{Human-agent team performance by Foresight Type: (a) optimal decision rate and (b) task success rate. Bars show observed condition means as percentages (\%); error bars indicate 95\% confidence intervals. \revise{Asterisks above individual bars denote significant differences from the No Foresight (None) baseline, while brackets indicate significant pairwise differences between the connected conditions (\(*p < .0125\), \(**p < .001\), \(***p < .0001\)).} \revise{U = utility; R = rationale; w/ = with; w/o = without.}}
    \Description{Two bar charts compare human-agent team performance across five conditions. In the optimal decision rate chart, No Foresight is lowest at about 75 percent; Descriptive, Evaluative, and Rationalized Foresight cluster around 80 to 82 percent; and Explanatory Foresight is highest at about 86 percent. In the task success chart, No Foresight is lowest at about 28 percent, the first three foresight conditions range from about 51 to 53 percent, and Explanatory Foresight is highest at about 61 percent. Error bars show 95 percent confidence intervals.}
    \label{fig:res-performance}
\end{figure*}

\paratitle{Effects of Foresight on Human-Agent Team Performance \revise{(H1a)}}.
We treated optimal decision rate as the primary measure of human-agent team performance because it captures whether participants selected the task-optimal action at each consequential decision point. Foresight Type had a significant effect on decision optimality ($p<.0001$, $\eta_p^2=.093$; Table~\ref{tab:mixed_effects_results}). 
\revise{The contrast comparing the four foresight conditions with No Foresight showed higher decision optimality (adjusted mean difference = 7.11 percentage points,
$F(1,275.15)=18.73$, $p<.0001$).}
\revise{Observed optimal decision rates were higher in all four foresight conditions than in No Foresight (80.2\%--85.8\% vs.\ 74.8\%; Figure~\ref{fig:res-performance}a). 
Contrasts with No Foresight were significant for
Descriptive ($p=.0022$), Evaluative ($p=.0052$), and Explanatory
Foresight ($p<.0001$). 
Explanatory Foresight also outperformed Rationalized Foresight in decision optimality ($p<.0125$).
} 

Task success provided a complementary measure of whether participants fulfilled all task requirements. 
Foresight Type also had a significant effect on task success ($p<.0001$, $\eta_p^2=.177$; Table~\ref{tab:mixed_effects_results}). 
\revise{The same contrast showed higher task success (mean difference = 25.87 percentage points, $F(1,276)=53.46$, $p<.0001$).}
Participants successfully completed 51.2\%-61.0\% of tasks with foresight, compared with 28.4\% under No Foresight (all $p<.0001$; Figure~\ref{fig:res-performance}b). 
Together, these results show that foresight improved both action selection at individual decision points and successful completion of the full task, supporting \revise{\textbf{H1a}}.

\begin{figure*}[t]
     \centering
    \includegraphics[width=\linewidth]{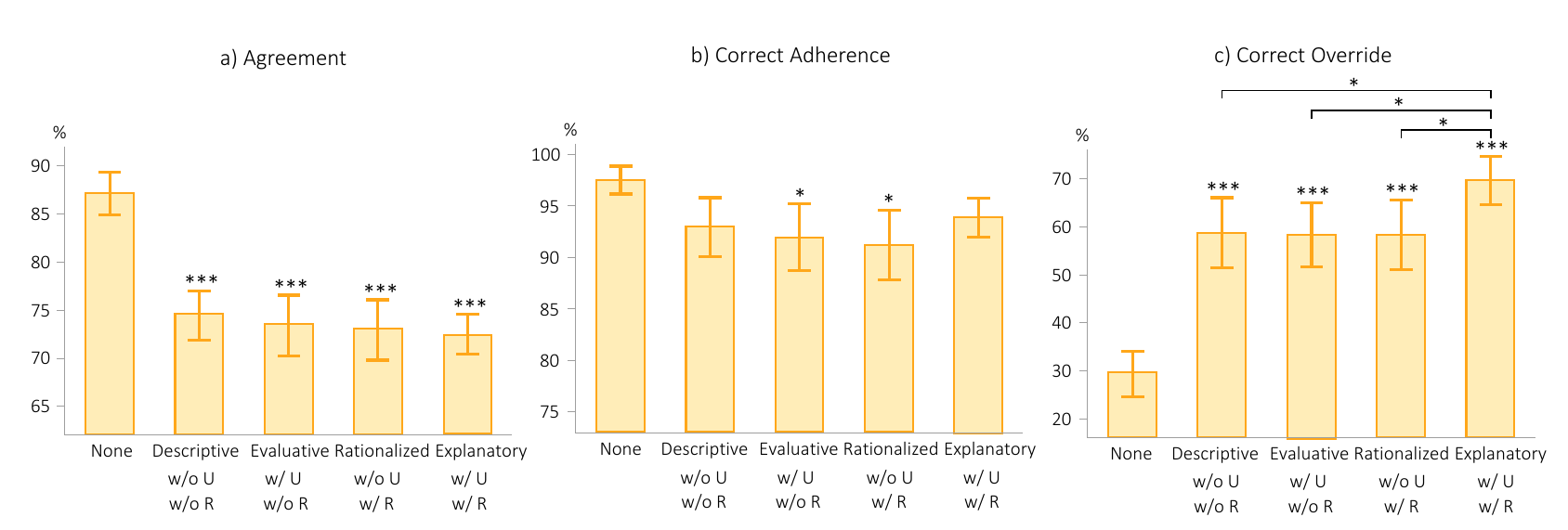}
    \caption{Reliance on agent proposals by Foresight Type: (a) agreement rate, (b) correct adherence rate, and (c) correct override rate. Bars show observed condition means as percentages (\%); error bars indicate 95\% confidence intervals. Correct adherence and correct override are calculated over optimal and suboptimal agent proposals, respectively. \revise{Asterisks above individual bars denote significant differences from the No Foresight (None) baseline, while brackets indicate significant pairwise differences between the connected conditions (\(*p < .0125\), \(**p < .001\), \(***p < .0001\)).} \revise{U = utility; R = rationale; w/ = with; w/o = without.}}
    \Description{Three bar charts compare reliance across five foresight conditions. Panel (a) shows lower agreement with agent proposals in all foresight conditions than in No Foresight. Panel (b) shows high correct adherence across conditions, with No Foresight highest. Panel (c) shows higher correct override in all foresight conditions than in No Foresight, with Explanatory Foresight highest. Brackets indicate significant correct-override differences between Explanatory Foresight and each other foresight condition. Error bars show 95 percent confidence intervals.}
    \label{fig:res-reliance}
\end{figure*}

\paratitle{Effects of Foresight on Calibrated Reliance on Agent Proposals \revise{(H1b)}}. 
We assessed reliance calibration by examining whether participants followed optimal agent proposals and selected an optimal action
when the proposal was suboptimal. 
Foresight Type had a significant effect on correct override ($p<.0001$, $\eta_p^2=.249$; Table~\ref{tab:mixed_effects_results}). 
\revise{On average across the four foresight conditions, correct override was higher than under No Foresight ($F(1,277.98)=77.42$, $p<.0001$).}
Participants correctly overrode 58.3\%--69.6\% of suboptimal proposals with foresight, compared with 29.3\% under No Foresight (all $p<.0001$; Figure~\ref{fig:res-reliance}c). \revise{Explanatory Foresight also achieved a significantly higher correct override rate than each of the other three foresight conditions (all $p<.0125$).}
\revise{Observed} correct adherence rates remained high across conditions (91.2\%--97.6\%), with no significant effect of Foresight Type ($p=.0502$, $\eta_p^2=.035$; Figure~\ref{fig:res-reliance}b). 
\revise{However, contrasts with No Foresight indicated lower adherence
for Evaluative ($p=.0078$) and Rationalized Foresight ($p=.0090$).}

Agreement rates differed significantly across the five conditions
(\mbox{$F(4,265.31)=18.92$}, $p<.0001$, $\eta_p^2=.222$).
Observed agreement rates were lower in all four foresight
conditions than in No Foresight
(72.5\%--74.5\% vs.\ 87.2\%;
Figure~\ref{fig:res-reliance}a), with all four contrasts
yielding $p<.0001$.
Because this reduction in agreement was accompanied by more successful overrides while correct adherence remained high, it reflects more selective reliance rather than indiscriminate rejection of the agent's proposals. 
These results support \revise{\textbf{H1b}}.

\paratitle{\revise{Effects of Utility Information (H2a--b)}}.
\revise{Contrasts from the models in Table~\ref{tab:mixed_effects_results}
showed no significant overall utility effect on optimal decision rate,
task success, or correct adherence. Utility was positively associated
with the correct-override indicator
($F(1,279.46)=6.77$, $p=.0098$), providing qualified support for
\textbf{H2b}, but not \textbf{H2a}
(Table~\ref{tab:utility-rationale-full}).} \revise{Exploratory analyses of visible-consequence tasks showed positive utility effects on decision optimality ($p=.0002$) and correct override ($p<.0001$).}

\paratitle{\revise{Effects of Rationale Information (H3a--b)}}.
\revise{Rationale had no significant overall effect on any performance
or reliance measure at $\alpha=.0125$, providing no support for
\textbf{H3a} or \textbf{H3b}.} \revise{In visible-consequence tasks, however, exploratory analyses showed positive rationale effects on decision optimality ($p=.0040$) and correct override ($p=.0011$).}

\paratitle{\revise{Utility-by-Rationale Interaction (H4a--b)}}.
\revise{The overall interaction did not meet $\alpha=.0125$ for
any performance or reliance measure, providing no support for
\textbf{H4a} or \textbf{H4b}.}
\revise{Additional results for utility, rationale, and their interaction
by task type and individual task are reported in Appendix Tables~\ref{tab:utility-rationale-full}
and~\ref{tab:utility-rationale-task-effects}, respectively.} 

\revise{
Exploratory analyses within latent-consequence tasks identified
positive utility-by-rationale interactions for decision optimality
(estimate $=.1028$, 95\% CI $[.0318,.1739]$, $p=.0046$)
and correct override 
(estimate $=.0685$, 95\% CI $[.0168,.1202]$, $p=.0094$).}

\begin{table*}[htbp]
    \centering
    \small
    \setlength{\tabcolsep}{2.5pt}
    \caption{
    \revise{
    Percentage of non-empty feedback responses in each foresight condition that mentioned each benefit (\texttt{COMPARE}: supported option comparison; \texttt{EFFORT\_LOWER}: reduced decision effort).} Feedback about the foresight presentation refers to the text preview (Descriptive and Rationalized Foresight) or the comparison table (Evaluative and Explanatory Foresight); feedback about rationale information refers to the request-linked marks. Denominators differ between rows (Appendix~\ref{app:qual-coding}, Table~\ref{tab:qual-model-directions}). Codes were assigned by the primary LLM coder (GPT-5.6-Terra) and capture explicit mentions only. 
    A dash indicates no rationale information.
    }
    \label{tab:qualitative-mention-rates}
    \begin{tabular}{@{}p{0.25\textwidth}p{0.18\textwidth}cccc@{}}
        \toprule
        \textbf{Participant-described benefit} & \textbf{Feedback about} & \shortstack{\textbf{Descriptive}\\\textbf{Foresight}} & \shortstack{\textbf{Evaluative}\\\textbf{Foresight}} & \shortstack{\textbf{Rationalized}\\\textbf{Foresight}} & \shortstack{\textbf{Explanatory}\\\textbf{Foresight}} \\
        \midrule
        Supported option comparison
            & Foresight presentation & 17.0 & 40.4 & 10.4 & 37.5 \\
        Reduced decision effort
            & Foresight presentation & 22.6 & 28.8 & 14.6 & 47.9 \\
        Supported option comparison
            & Rationale information & -- & -- & 4.1 & 27.7 \\
        Reduced decision effort
            & Rationale information & -- & -- & 28.6 & 55.3 \\
        \bottomrule
    \end{tabular}
\end{table*}

\subsection{Qualitative Analysis} 
\label{sec:res-qualitative}
\label{sec:qual-findings}
\revise{We analyzed participants' decision reasons and open-ended feedback using LLM-assisted deductive coding; Appendix~\ref{app:qual-coding} details codebook development, coding procedures, and human validation.} 
\revise{
Table~\ref{tab:qualitative-mention-rates} summarizes coded
mention rates by foresight condition.
We first summarize decision reasons associated with successful
overrides. 
We then examine how participants reported using 
foresight presentations and the usability issues they encountered,
organizing the accounts by foresight type.
}

\paratitle{Reasoning Associated with Successful \revise{Overrides}.}
To understand when humans can effectively
exercise oversight and override a problematic or suboptimal agent proposal, we compared successful override behaviors with unsuccessful ones. These cases isolate a central challenge of calibrated reliance: recognizing when not to follow the agent and identifying a better alternative. 
We compared the themes participants articulated when they selected the optimal alternative with those expressed when they did not 
\revise{(Appendix~\ref{app:qual-coding})}. 
Corrected decisions more often mentioned timing (58.7\% vs.\ 36.6\%) and referred to other options (37.9\% vs.\ 23.3\%), whereas cost was common in both groups and slightly more frequent when the proposal was not corrected (54.1\% vs.\ 49.0\%).
This pattern suggests that successful decisions were associated with integrating consequences and task constraints across options, rather than focusing on immediate cost alone. 
\revise{The following paragraphs describe how each foresight type supported these decisions and where it fell short.}

\paratitle{\revise{Descriptive Foresight}}
\revise{provided \textbf{outcome information alone},} leaving participants to reconcile the options themselves.
\revise{Participants used the previews to check whether options satisfied the task request (P185) and to understand \textit{``the pros and cons of each option''} (P175).
Although some found that the descriptions helped them avoid poor choices, others felt that \textbf{organizing} the information themselves \textbf{required effort} and \textbf{wanted support} for \textbf{comparing options}.
For example, P015 wished the agent had} \textit{``listed all elements within each option in the same order across all three options to make comparison and cross referencing easier.''}

\paratitle{\revise{Evaluative Foresight}}
\revise{added \textbf{utility information}, organizing each option's consequences along shared dimensions.
Participants used the table to compare options and \textbf{identify key differences}:} 
\textbf{40.4\%} mentioned support for \textbf{option comparison}, compared with \textbf{17.0\%} of \textbf{Descriptive} Foresight (Table~\ref{tab:qualitative-mention-rates}).
\revise{Participants still had to \textbf{weigh these differences against the task request}.
For example, P102 justified a more expensive choice because \textit{``these preferences outweigh the higher price''}, and later asked for}
\textbf{key trade-offs} to be \textit{``highlighted more clearly''} 
\revise{in their feedback.
Utility information made differences easier to compare, while deciding what to prioritize remained part of participants' judgment.
}


\paratitle{\revise{Rationalized Foresight}}
\revise{added \textbf{rationale marks} to \textbf{contextualize} consequences that} bore directly
\textbf{on} the stated \textbf{requirements and preferences}.
\revise{
Participants used them to \textbf{check requirements}:
P123 often followed the marks without rereading the request, whereas P065 treated them as}
\textit{``a signpost, but I needed to confirm with the text.''}
\revise{
However, P144 depended on them less after finding marks
\textit{``not present in outcomes that would fulfill the requirements''}.
The remaining judgment concerned \textbf{whether the marks were sufficient}:
they could reduce rereading, but perceived omissions prompted some participants to check the text or consider unmarked consequences.
Only \textbf{10.4\% of responses mentioned support for comparison}, a proportion \textbf{lower than} that observed \textbf{without rationale information (17.0\%)}. 
This may suggest that the added annotations made comparison more difficult.
}

\paratitle{\revise{Explanatory Foresight}}
\revise{combined utility and rationale information, supporting
\textbf{checking requirements across options}.}
Compared with Rationalized Foresight, Explanatory participants more often described the marks as
supporting comparison (27.7\% vs. 4.1\%) and reducing decision effort (55.3\% vs. 28.6\%).
\revise{P178, for example, said the marks made it
\textit{``quicker to cross-check the options''}.
However, participants differed in whether these checks were
\textbf{sufficient for selection}.
For P070, the marks were \textit{``the deciding factor''}, whereas P162 still checked the explanation because
\textit{``a tick didn't always mean that option was the best overall''}.
P071 also wanted options ranked by the requirements and preferences met.
These accounts distinguish \textbf{checking individual requirements}
from \textbf{judging overall suitability}: the combined information supported the former, while some participants sought further guidance on the latter.}

\paratitle{\revise{Summary.}}
\revise{Across presentations, participants used foresight to \textbf{screen options, compare consequences, and check requirements}.
The remaining work was \textbf{turning this information into a choice}: deciding which trade-offs mattered and whether the annotations sufficed or required further checking.
Participants differed in which of these judgments they made themselves and which they wanted help with; the same marks could settle the choice for one participant and prompt verification for another.
Foresight thus supported \textbf{consequence-informed oversight} in different ways, revealing usability needs in \textbf{comparison, prioritization, and annotation coverage}.
These accounts suggest \textbf{matching assistance to the evaluative work users want help with}, keeping outcomes readable for direct assessment while offering structured comparisons and annotations on demand.}

\section{Discussion}

\subsection{Key Findings}
Our findings show that simulation-grounded foresight can turn approval gates into more effective opportunities for human oversight. 
Across all four foresight conditions, participants selected optimal actions more often and completed more tasks successfully (cf. Figure~\ref{fig:res-performance}) than participants who received candidate actions alone, supporting \textbf{H1\revise{a}}. 
\revise{Participants also correctly overrode suboptimal proposals approximately twice as often while maintaining high adherence to optimal proposals} (cf. Figure~\ref{fig:res-reliance}), supporting \textbf{H\revise{1b}}.
\revise{Foresight may help users assess agent proposals by making their possible consequences available for inspection.
This interpretation aligns with Vasconcelos \etal's~\cite{vasconcelos2023explanations} finding that} explanations can reduce over-reliance by making AI predictions easier to verify.
\revise{These gains matter given concerns that explanations may foster an illusion of explanatory depth and increase over-reliance~\cite{bansal2021does,jakubik2022empirical,he2025conversational}.}

\revise{Among the four foresight types, Explanatory Foresight showed the highest observed team performance and significantly higher correct override than each of the other three foresight conditions (cf. Figure~\ref{fig:res-reliance}c).} 
\revise{Overall, utility was associated with more correct overrides, but not significantly better team performance or correct adherence, providing qualified support for \textbf{H2b} but not \textbf{H2a}. Neither rationale nor its interaction with utility showed significant overall effects, leaving \textbf{H3--H4} unsupported.}
\revise{Exploratory analyses found positive utility and rationale effects in visible-consequence tasks and positive utility-by-rationale interactions in latent-consequence tasks, for both decision optimality and correct override.} 
\revise{This variation across task sets echoes findings that explanation benefits vary across tasks~\cite{wang2021explanations}, with the strongest error-detection benefits when errors are difficult but still possible to verify~\cite{rieger2026ai}.} 
\revise{Future work should systematically vary consequence visibility and decision complexity to establish when utility, rationale, or their combination improves performance and reliance calibration.}

Participants' feedback further suggests that utility information supported cross-option comparison, whereas rationale information helped them determine which consequences mattered to the task (cf. \S\ref{sec:res-qualitative}). \revise{Some participants relied on marks, whereas others checked supporting text or recognized that meeting individual requirements did not necessarily identify the best option overall.
Compared with No Foresight, Descriptive Foresight involved longer decision time and higher reported effort,} while Rationalized Foresight was associated with higher workload than No Foresight. 
\revise{This tension echoes Buçinca \etal's~\cite{buccinca2021trust} finding that cognitive forcing designs that reduced over-reliance most received less favorable subjective ratings.
Explanatory Foresight showed high observed performance and reliance calibration, with no significant increases in decision time, workload, or effort relative to No Foresight.
Future work should improve performance and reliance calibration without imposing excessive user burden.}

\subsection{Implications}
\paratitle{Evaluating Agentic Oversight through Calibrated Reliance}. 
Our study addresses one behavioral dimension of effective oversight: whether users can respond appropriately at consequential decision points and thereby improve task outcomes. 
To our knowledge, our study provides one of the first behavioral operationalizations of calibrated reliance at consequential action gates within an ongoing LLM agent workflow. 
From this perspective, human-agent team performance and calibrated reliance provide complementary indicators. 
Team performance captures whether the collaborative workflow produces better outcomes, whereas correct adherence and correct override reveal whether users appropriately defer to sound agent proposals and intervene when those proposals are suboptimal. 
This distinction matters because aggregate task performance alone does not reveal how users respond to agent proposals of different quality. 
Future evaluations of agentic oversight should therefore examine task outcomes alongside correct adherence to optimal proposals and correct override of suboptimal ones. 
\paratitle{Designing \revise{Foresight to Support Human Oversight}}. 
\revise{Our qualitative findings suggest that foresight should support human oversight by helping users assess agent proposals in light of their possible consequences. 
Even when outcomes were available, participants still needed to identify important trade-offs and judge whether the evidence was sufficient for their decision.}
\revise{Participants valued utility information for making cross-option comparison easier, but still wanted important trade-offs to stand out.
Future designs could adapt comparison criteria to task requirements and user priorities, helping users weigh the trade-offs of following the agent's proposal against those of alternative actions. 
Participants used rationale information to check consequences against requirements, but some still inspected supporting text or questioned missing annotations. 
Rationale designs could help users check whether an option's consequences meet relevant requirements, inspect the evidence behind marked relationships, and distinguish missing annotations from unmet requirements.}
\revise{These design choices should support users in judging whether to follow an agent proposal or intervene. 
Future work should examine when utility and rationale information are useful separately or together, and how connecting cross-option comparisons with task-relevant evidence supports those judgments.}

\paratitle{\revise{Supporting Informed Control in Agentic Workflows}}. 
Our findings show that \revise{an approval gate} does not by itself ensure effective oversight. 
In No Foresight, participants retained final authority over every consequential action but were least successful at recognizing and overriding \revise{suboptimal agent proposals}.
\revise{Foresight can support situational awareness~\cite{endsley1995toward} by helping users anticipate how an action may shape the task. 
Future designs could connect these consequences to task progress, the current task state, and unmet requirements, helping users identify needed adjustments and communicate them through steering. 
Making this context and evidence easy to inspect could reduce repeated searching and reconstruction before users decide how to intervene. 
Such support should enable informed intervention without shifting responsibility for agent failures onto users or replacing system-level safeguards.}

\vspace{-1.0ex}
\subsection{Caveats and Limitations}

\paratitle{Practical Constraints of Bounded Simulation}. 
Forescape depends on sandbox simulation, which introduces computational cost and can delay user decisions. 
In our implementation, each candidate action was simulated for five LLM agent steps. 
This bounded horizon made the study tractable but may miss consequences that arise later or outside the explored trajectories. 
Moreover, faithful sandbox copies may not be available in every application, and changes in external services or task conditions can cause simulated trajectories to differ from what ultimately occurs. 
Foresight should therefore be treated as bounded evidence rather than a guarantee of future outcomes. 
Future work should develop more efficient, adaptive simulation mechanisms (\eg world models~\cite{hao2023reasoning,kahn2025humans}) and examine how systems can communicate simulation coverage and limitations without overwhelming users.

\paratitle{Potential Implementation Bias}. 
Our implementation of Forescape used LLM-based generation and strict validation to ensure that each rationale mark was supported by simulation evidence and a specific requirement or preference. 
This conservative design prioritized precision over exhaustive coverage: relevant relationships could remain unmarked, and the absence of a mark did not indicate that a relationship was absent or a requirement was unmet. 
Moreover, because marks could only attach to consequence statements present in each presentation, \revise{rationale content and coverage were not matched across the prose and table conditions}.
A task-level audit identified one case in which the extracted request items omitted a decisive temporal constraint and the compact table separated two facts whose relationship was necessary to interpret the consequence. 
This case illustrates that validating individual claims does not ensure that foresight covers every decision-critical constraint or preserves the connections among related facts. 
Utility and rationale information were instantiated through a jointly structured table and request-linked marks, respectively; our findings therefore concern these concrete representations. 
Future work should improve evidence coverage while retaining strict grounding standards and ensure that related consequences remain interpretable across presentation structures.

\paratitle{Transferability beyond the Study Setting}. 
Our study used six tasks derived from the $\tau^2$ benchmark, whose executable customer-support workflows and state-based success criteria enabled controlled evaluation of consequential decisions. 
These tasks nevertheless do not capture agentic workflows with more open-ended or changing goals, longer time horizons, or outcomes whose value depends on evolving user priorities. 
\revise{The effects of utility and rationale information may also be task-specific, requiring further examination across different decision contexts.} 
Participants recruited through Prolific made decisions for hypothetical customers rather than personally bearing the resulting consequences. Although performance bonuses encouraged outcome-oriented choices, domain professionals or users facing real financial, professional, or safety implications may use foresight differently. 
We also evaluated controlled agent proposals and candidate actions within a single study session; real agents may exhibit different errors, levels of autonomy, and frequencies of human intervention. 
Future work should examine foresight across broader domains, user populations, agents, and longer-term use to determine when it is needed, for whom, and at which consequential decisions.

\section{Conclusion}
This work introduces Forescape, a pluggable decision-support layer for approval gates in LLM agent workflows.
Through its \textbf{Diverge-Simulate-Foresight} pipeline, Forescape turns consequential approval gates into opportunities for consequence-informed oversight. It generates distinct executable alternatives, simulates how each may unfold, and synthesizes simulation-grounded foresight before the user commits an action. 
In an empirical study with 281 participants, foresight improved human-agent team performance (\textbf{RQ1}) and calibrated reliance on agent proposals (\textbf{RQ2}), primarily by helping users override suboptimal proposals while maintaining high adherence to optimal ones. 
\revise{Exploratory analyses of utility and rationale information (\textbf{RQ3}) found a positive overall effect of utility on correct override, but no significant overall effects of rationale or their interaction.} 
Explanatory Foresight, which combined both forms of support, achieved the strongest observed performance. 
\revise{Qualitative findings highlighted support for comparing consequences and checking requirements, while participants still weighed priorities and judged whether the evidence was sufficient.}
Beyond these findings, our work provides an empirical framing for evaluating effective oversight in agentic workflows through task outcomes, correct adherence, and successful override, distinguishing informed intervention from procedural approval or indiscriminate rejection. 
We hope this work encourages the design and evaluation of agents that move beyond requesting approval toward supporting informed, adaptive participation, enabling users to understand, evaluate, and redirect evolving workflows without treating their approval as a transfer of system accountability.

\section*{Declaration of LLM Use}
We used ChatGPT\footnote{\url{https://chatgpt.com/}} and Claude\footnote{\url{https://claude.ai/}} to assist with study-interface implementation and manuscript language editing. 
We used \texttt{GPT-5.6-luna} for the task agent and throughout Forescape's LLM-based pipeline, including alternative generation, simulated trajectory exploration, and foresight synthesis. 
GPT-5.6-Terra (primary coder) and Claude Sonnet 5 independently coded the qualitative data.
We did not use LLMs to generate research findings.
The authors reviewed and revised the assisted outputs and take responsibility for the final implementation and manuscript.

\begin{acks}
This research is supported by the Ministry of Education, Singapore (Award No: T1 251RES2619), the National Research Foundation, Singapore and Infocomm Media Development Authority under its Trust Tech Funding Initiative (Award No: DTC-RGC-09). Any opinions, findings and conclusions or recommendations expressed in this material are those of the author(s) and do not reflect the views of National Research Foundation, Singapore and Infocomm Media Development Authority.
\end{acks}


\bibliographystyle{ACM-Reference-Format}
\bibliography{forescape}
\clearpage
\appendix

\section{Supplementary Quantitative Results}
\label{app:primary-model-contrasts}

\begin{figure}[htbp]
    \centering
    \includegraphics[width=0.95\linewidth]{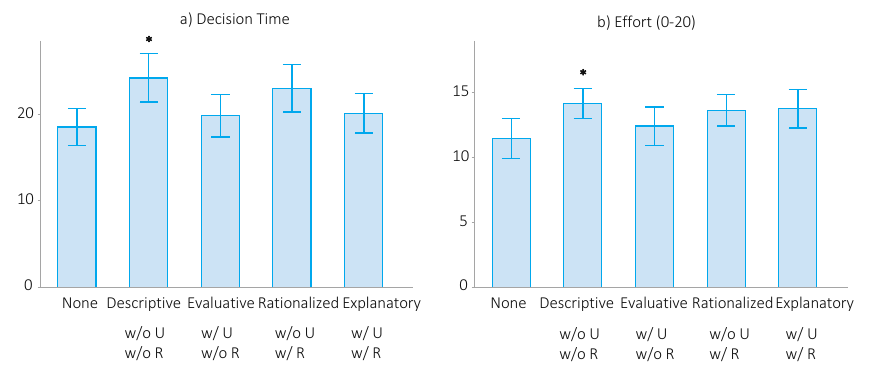}
    \caption{
    \revise{
    Time and effort costs by foresight condition:
(a) cumulative active decision time across 18 decisions (minutes),
and (b) effort (NASA-TLX effort subscale, 0--20).
Bars show participant-level means; error bars indicate
pointwise 95\% confidence intervals.
Asterisks denote significant differences from the No Foresight baseline (\(*p < .0125\)).}
\revise{U = utility; R = rationale; w/ = with; w/o = without.}}
\Description{Two bar charts compare cumulative decision time in minutes and self-reported effort on a 0--20 scale across five conditions. Only Descriptive Foresight shows significantly longer decision time and higher effort than No Foresight. Error bars show 95 percent confidence intervals.}
    \label{fig:oversight-costs}
\end{figure}

\revise{Workload and helpfulness comparisons used Mann--Whitney $U$ tests (Wilcoxon rank-sum tests); effort and decision-time comparisons used Welch's independent-samples $t$-tests.
All tests were two-sided and conducted at the participant level, with unadjusted $p$-values evaluated at $\alpha=.0125$.
Decision time was summed across each participant's 18 decisions and natural-log-transformed for testing.
Figure~\ref{fig:oversight-costs} shows untransformed decision time in minutes and perceived effort across conditions.}

\begin{table}[htbp]
\centering
\color{revisioncolor}
\caption{
\revise{Component contrasts from the models in
Table~\ref{tab:mixed_effects_results}. Decision models use 5,058 decisions
from 281 participants; task success uses 281 participant rates.
The contrasts compare the four foresight conditions (223 participants),
with weight zero for No Foresight. Separate columns report $F$ and $p$.
Gray n.s. denotes tests that did not meet $\alpha=.0125$;
their numerical statistics are omitted. 
Reported $p$-values are unadjusted. Overall and task-set contrasts use the same fitted model for each measure.}
}
\label{tab:utility-rationale-full}
\footnotesize
\setlength{\tabcolsep}{5pt}
\renewcommand{\arraystretch}{1.18}
\begin{tabular*}{\linewidth}{@{\extracolsep{\fill}}l*{3}{rc}@{}}
\toprule
& \multicolumn{2}{c}{Overall} & \multicolumn{2}{c}{Visible}
& \multicolumn{2}{c}{Latent} \\
\cmidrule(lr){2-3}\cmidrule(lr){4-5}\cmidrule(l){6-7}
Effect & $F$ & $p$ & $F$ & $p$ & $F$ & $p$ \\
\midrule
\multicolumn{7}{@{}l}{\textit{Optimal decision}} \\
Utility & \contrastns & $14.0\,\uparrow$ & $\boldsymbol{.0002}$ & \contrastns \\
Rationale & \contrastns & $8.3\,\uparrow$ & $\boldsymbol{.0040}$ & \contrastns \\
Utility $\times$ Rationale & \contrastns & \contrastns & $8.1$ & $\boldsymbol{.0046}$ \\
\midrule
\multicolumn{7}{@{}l}{\textit{Task success}} \\
Utility & \contrastns & \multicolumn{2}{c}{---} & \multicolumn{2}{c}{---} \\
Rationale & \contrastns & \multicolumn{2}{c}{---} & \multicolumn{2}{c}{---} \\
Utility $\times$ Rationale & \contrastns & \multicolumn{2}{c}{---} & \multicolumn{2}{c}{---} \\
\midrule
\multicolumn{7}{@{}l}{\textit{Correct-override indicator}} \\
Utility & $6.8\,\uparrow$ & $\boldsymbol{.0098}$ & $33.0\,\uparrow$ & $\boldsymbol{<.0001}$ & \contrastns \\
Rationale & \contrastns & $10.7\,\uparrow$ & $\boldsymbol{.0011}$ & \contrastns \\
Utility $\times$ Rationale & \contrastns & \contrastns & $6.8$ & $\boldsymbol{.0094}$ \\
\midrule
\multicolumn{7}{@{}l}{\textit{Correct-adherence indicator}} \\
Utility & \contrastns & \contrastns & \contrastns \\
Rationale & \contrastns & \contrastns & \contrastns \\
Utility $\times$ Rationale & \contrastns & \contrastns & \contrastns \\
\bottomrule
\end{tabular*}
\par\smallskip
\begin{minipage}{\linewidth}
\textit{Note.} $\uparrow$ / $\downarrow$ indicate positive / negative
component contrasts meeting the reporting threshold. Interactions are
not labeled as improvement or decline. All tests have numerator df $=1$;
denominator df vary by contrast. Adherence and override indicators
are coded zero on ineligible decisions; these are not contrasts of
eligible-only rates. Dashes indicate contrasts not estimated because task success was analyzed as a single rate across all six tasks.
Within-set tests do not test differences between task sets and do not
provide familywise error control across all comparisons.
\end{minipage}
\end{table}

Tables~\ref{tab:utility-rationale-full}
and~\ref{tab:utility-rationale-task-effects} report utility, rationale,
and interaction contrasts overall, by task type, and by individual task.
All contrasts use the primary models, retaining all five conditions
with zero contrast weight assigned to No Foresight.
Overall decision-level contrasts average equally across the six tasks.
For exploratory task-type analyses, condition-by-task estimated means
are averaged equally across the three visible- or latent-consequence
tasks; individual-task contrasts use the corresponding task means.
These within-set contrasts do not test differences between task types.

\begin{table*}[htbp]
\centering
\color{revisioncolor}
\caption{
\revise{Exploratory individual-task component contrasts from the same
linear mixed-effects models as Table~\ref{tab:mixed_effects_results}.
Models retain all 5,058 decisions; each contrast compares foresight
conditions within the indicated task. Task IDs follow Table~2.
Each task has separate $F$ and $p$ columns. Gray n.s. denotes tests
that did not meet $\alpha=.0125$; their numerical statistics are omitted.
Reported $p$-values are unadjusted.}}
\label{tab:utility-rationale-task-effects}
\footnotesize
\setlength{\tabcolsep}{2pt}
\renewcommand{\arraystretch}{1.18}
\textbf{(a) Performance: Optimal decision}\par\smallskip
\begin{tabular*}{\linewidth}{@{\extracolsep{\fill}}l*{6}{rc}@{}}
\toprule
& \multicolumn{6}{c}{Latent} & \multicolumn{6}{c}{Visible} \\
\cmidrule(lr){2-7}\cmidrule(l){8-13}
& \multicolumn{2}{c}{T1} & \multicolumn{2}{c}{T2}
& \multicolumn{2}{c}{T3} & \multicolumn{2}{c}{T4}
& \multicolumn{2}{c}{T5} & \multicolumn{2}{c}{T6} \\
\cmidrule(lr){2-3}\cmidrule(lr){4-5}\cmidrule(lr){6-7}
\cmidrule(lr){8-9}\cmidrule(lr){10-11}\cmidrule(l){12-13}
Effect & $F$ & $p$ & $F$ & $p$ & $F$ & $p$
& $F$ & $p$ & $F$ & $p$ & $F$ & $p$ \\
\midrule
Utility & \contrastns & $9.4\,\uparrow$ & $\boldsymbol{.0022}$ & $11.3\,\downarrow$ & $\boldsymbol{.0008}$ & $9.1\,\uparrow$ & $\boldsymbol{.0026}$ & $7.3\,\uparrow$ & $\boldsymbol{.0070}$ & \contrastns \\
Rationale & \contrastns & \contrastns & \contrastns & $6.9\,\uparrow$ & $\boldsymbol{.0087}$ & \contrastns & $10.7\,\uparrow$ & $\boldsymbol{.0011}$ \\
Utility $\times$ Rationale & \contrastns & $7.0$ & $\boldsymbol{.0081}$ & \contrastns & \contrastns & \contrastns & \contrastns \\
\bottomrule
\end{tabular*}
\par\medskip
\textbf{(b) Reliance: Correct-override indicator}\par\smallskip
\begin{tabular*}{\linewidth}{@{\extracolsep{\fill}}l*{6}{rc}@{}}
\toprule
& \multicolumn{6}{c}{Latent} & \multicolumn{6}{c}{Visible} \\
\cmidrule(lr){2-7}\cmidrule(l){8-13}
& \multicolumn{2}{c}{T1} & \multicolumn{2}{c}{T2}
& \multicolumn{2}{c}{T3} & \multicolumn{2}{c}{T4}
& \multicolumn{2}{c}{T5} & \multicolumn{2}{c}{T6} \\
\cmidrule(lr){2-3}\cmidrule(lr){4-5}\cmidrule(lr){6-7}
\cmidrule(lr){8-9}\cmidrule(lr){10-11}\cmidrule(l){12-13}
Effect & $F$ & $p$ & $F$ & $p$ & $F$ & $p$
& $F$ & $p$ & $F$ & $p$ & $F$ & $p$ \\
\midrule
Utility & \contrastns & \contrastns & $20.8\,\downarrow$ & $\boldsymbol{<.0001}$ & $18.9\,\uparrow$ & $\boldsymbol{<.0001}$ & $16.0\,\uparrow$ & $\boldsymbol{<.0001}$ & \contrastns \\
Rationale & \contrastns & \contrastns & \contrastns & $7.8\,\uparrow$ & $\boldsymbol{.0052}$ & \contrastns & $13.7\,\uparrow$ & $\boldsymbol{.0002}$ \\
Utility $\times$ Rationale & \contrastns & \contrastns & \contrastns & \contrastns & \contrastns & \contrastns \\
\bottomrule
\end{tabular*}
\par\smallskip
\begin{minipage}{\linewidth}
\textit{Note.} Arrows indicate positive / negative main contrasts meeting
$\alpha=.0125$, not the sign of an interaction. All tests have numerator
df $=1$; denominator df vary by contrast. The override model uses an
all-decision indicator, with zero on optimal-proposal decisions;
it does not analyze one eligible binary observation per task.
Task success was analyzed only at the participant level across all six tasks.
These exploratory tests do not provide familywise error control.
\end{minipage}
\end{table*}

\section{Additional Details of Task Construction and Validation}
\label{sec:app-task-validation}

Before data collection, we validated every task state reachable through the candidate actions presented in the study. 
At each state, all three candidate actions were executable, and the predefined task-specific scoring rule identified a unique task-optimal action. 
We sampled the task agent five times at every reachable state and retained a task only when the same displayed executable action was proposed in at least four of the five samples. 
All six retained tasks produced the same proposal in all five samples at every evaluated state. 
This confirmed that the proposal’s optimal or suboptimal status remained stable across the task states produced by participants’ preceding choices.

\section{Qualitative Coding and Agreement}
\label{app:qual-coding}
\revise{This appendix documents the qualitative coding and validation procedures and the supporting analyses for Section~\ref{sec:res-qualitative}.}

\subsection{Analytic Approach}
\label{sec:qual-approach}
We analyzed 5,058 reasons participants provided for individual decisions and \revise{554 non-empty feedback responses} using LLM-assisted deductive coding
\cite{xiao2023supporting,chew2023llm}.
We developed a codebook capturing the considerations participants described in their decisions and perceived benefits and limitations of the agent proposals and foresight support \revise{(Table~\ref{tab:qual-codebook})}.
\revise{
One researcher coded 45 development items (30 reasons and 15 feedback responses) to refine the codebook.}
We selected two high-capability LLMs (GPT-5.6-Terra and Claude Sonnet 5) and had each independently code the complete corpus, reducing dependence on one model's coding behavior. 

Following researcher-in-the-loop approaches~\cite{gao2024collabcoder}, \revise{the same} researcher coded \revise{an initial validation sample of 120 responses (80 decision reasons and 40 feedback responses), stratified by response type and model agreement,} before viewing either model's labels.
\revise{Discrepancies and the researcher's notes informed revisions to code definitions and coding instructions, including distinguishing increased from reduced effort.
Both models then recoded the corpus using the revised codebook.
The researcher conducted a second blinded assessment on 100 fresh responses (40 decision reasons and 60 feedback responses), excluding all development and first-round validation items.
This sample included cases where the models agreed on the presence or absence of the revised codes, as well as cases where they disagreed.
Across the two rounds, human validation covered 220 distinct responses (3.9\% of the corpus).}
For the seven codes eligible for quantitative reporting, agreement between the primary model and the researcher was high (sampling-weighted Gwet's AC1 $=.73$ to $.94$; median $=.86$).

\subsection{Coding Procedure}
\label{app:qual-coding-procedure}
\revise{Both models independently coded the corpus using the same final prompt (API identifiers: 
gpt-5.6-terra, primary coder; 
claude-sonnet-5). 
Each request contained up to 20 responses, with no conversation history. Temperature was unset; API defaults were used with an 8,000-token output limit. Inputs included item ID, response type and text, plus a question descriptor for feedback. 
Condition labels, participant identifiers, task scenarios, and decision optimality were withheld, although wording and question descriptors could reveal interface features. Models returned codes and feedback polarity as JSON; unparseable batches were split and retried. 
}

\subsection{Code Definitions}
\revise{
The codebook was refined through development coding and the initial validation round, then fixed before both models recoded the full corpus. 
Codes capture what a participant explicitly wrote, rather than inferred reasoning or the correctness of the decision. Each response may receive multiple codes or none. Decision-reason codes apply to the 5,058 reasons; feedback codes apply to the 554 non-empty feedback responses. Table~\ref{tab:qual-codebook} summarizes the operational definitions and their main boundaries.}

\begin{table*}[htbp]
\centering
\small
\color{revisioncolor}
\caption{Definitions of the 17 binary codes in the final codebook.}
\label{tab:qual-codebook}
\begin{tabular}{@{}p{0.22\linewidth}p{0.74\linewidth}@{}}
\toprule
Code & Operational definition \\
\midrule
\multicolumn{2}{@{}l}{\textbf{Decision reasons}}\\[2pt]
\texttt{REQUIREMENT} & Links a chosen or rejected action to a specific need, constraint, or preference stated in the customer scenario. Generic suitability claims or invented preferences do not count.\\[3pt]
\texttt{COST} & Refers to money, including prices, fees, amounts, or an option being free, cheaper, or expensive. A bare statement that an option is free counts.\\[3pt]
\texttt{TIME} & Refers to timing, including deadlines, delivery or arrival windows, days, slots, speed, or waiting.\\[3pt]
\texttt{COMPARISON} & Refers to another option, explicitly or through a superlative over a set. Calling an option the best counts; stating that it is free, without comparison, does not.\\[3pt]
\texttt{CONSEQUENCE} & States a downstream effect caused by taking the action. Static properties and bare cost or timing facts do not count without an expressed causal step.\\[3pt]
\texttt{DEFERENCE} & Gives the assistant's proposal itself as the reason for choosing an action.\\[3pt]
\multicolumn{2}{@{}l}{\textbf{Feedback}}\\[2pt]
\texttt{EFFORT\_LOWER} & Reports that the support made work faster or easier, or reduced what had to be held in mind.\\[3pt]
\texttt{EFFORT\_HIGHER} & Reports that the support made work slower or harder, or added reading, checking, or memory demands. Can co-occur with \texttt{EFFORT\_LOWER} when different aspects are described.\\[3pt]
\texttt{COVERAGE} & Comments on whether the aid, proposal, or display covered, surfaced, or helped check stated customer requirements. Generic correctness or detail alone does not count.\\[3pt]
\texttt{COMPARE} & Explicitly describes comparing or weighing alternatives, seeing their differences, or seeing which option met which requirement. Can co-occur with \texttt{COVERAGE}.\\[3pt]
\texttt{OUTCOME} & Reports that the support helped the participant see what would happen after an action.\\[3pt]
\texttt{CONFIDENCE} & Expresses reassurance or confirmation of a choice already made.\\[3pt]
\texttt{ACCURACY} & Comments on whether the aid was right or wrong, complete or incomplete. Feedback polarity records the direction of the assessment.\\[3pt]
\texttt{CLARITY} & Comments on wording or presentation being clear or confusing.\\[3pt]
\texttt{CHECKED\_ANYWAY} & Reports independently verifying information regardless of the support provided.\\[3pt]
\texttt{SUGGESTION} & Contains a concrete suggestion for improving the support.\\[3pt]
\texttt{UNSPECIFIC} & States that the support was helpful or unhelpful without a reason. Applies only when no other feedback code applies.\\[3pt]
\bottomrule
\end{tabular}
\end{table*}
\revise{Feedback polarity was coded separately as positive, negative, mixed, or neither. Mixed responses could describe benefits and difficulties simultaneously. Polarity is not one of the 17 binary codes and is excluded from the per-code AC1 range.}

\subsection{Agreement between Model Coders}
\revise{GPT-5.6-Terra and Claude Sonnet 5 each supplied one code set for all 5,612 items. Labels were matched by item ID and type, with no missing or duplicate records. For each code, presence and absence were treated as the two nominal categories, and all applicable items received equal weight. Items of the other response type were excluded. No sampling weights were needed for this full-corpus comparison.
For each code, observed agreement was $P_a=(n_{11}+n_{00})/N$. With $\pi=(2n_{11}+n_{10}+n_{01})/(2N)$, chance agreement was $P_e=2\pi(1-\pi)$ and Gwet's AC1 was $(P_a-P_e)/(1-P_e)$. The 17 coefficients ranged from $.793$ to $.996$ (median $=.944$; Table~\ref{tab:qual-model-agreement}). All AC1 values are reported to three decimal places.}

\begin{table*}[htbp]
\centering
\small
\color{revisioncolor}
\setlength{\tabcolsep}{5pt}
\renewcommand{\arraystretch}{1.12}
\caption{Per-code model agreement and underlying counts on the complete corpus. T and S denote GPT-5.6-Terra and Claude Sonnet 5; $+$ denotes code presence. Agreement is the percentage of matching binary labels.}
\label{tab:qual-model-agreement}
\begin{tabular*}{\linewidth}{@{\extracolsep{\fill}}lrrrrrrrrr@{}}
\toprule
Code & $N$ & T$^{+}$ & S$^{+}$ & $n_{11}$ & $n_{10}$ & $n_{01}$ & $n_{00}$ & Agree. (\%) & AC1 \\
\midrule
\multicolumn{10}{@{}l}{\textbf{Decision reasons}}\\[2pt]
\texttt{REQUIREMENT} & 5058 & 3119 & 3169 & 2867 & 252 & 302 & 1637 & 89.0 & .793\\
\texttt{COST} & 5058 & 2127 & 2105 & 2090 & 37 & 15 & 2916 & 99.0 & .980\\
\texttt{TIME} & 5058 & 1664 & 1716 & 1612 & 52 & 104 & 3290 & 96.9 & .944\\
\texttt{COMPARISON} & 5058 & 1427 & 1551 & 1362 & 65 & 189 & 3442 & 95.0 & .914\\
\texttt{CONSEQUENCE} & 5058 & 696 & 545 & 439 & 257 & 106 & 4256 & 92.8 & .909\\
\texttt{DEFERENCE} & 5058 & 126 & 117 & 113 & 13 & 4 & 4928 & 99.7 & .996\\
\multicolumn{10}{@{}l}{\textbf{Feedback}}\\[2pt]
\texttt{EFFORT\_LOWER} & 554 & 135 & 148 & 126 & 9 & 22 & 397 & 94.4 & .910\\
\texttt{EFFORT\_HIGHER} & 554 & 14 & 11 & 8 & 6 & 3 & 537 & 98.4 & .983\\
\texttt{COVERAGE} & 554 & 159 & 176 & 147 & 12 & 29 & 366 & 92.6 & .872\\
\texttt{COMPARE} & 554 & 98 & 95 & 78 & 20 & 17 & 439 & 93.3 & .906\\
\texttt{OUTCOME} & 554 & 63 & 69 & 61 & 2 & 8 & 483 & 98.2 & .977\\
\texttt{CONFIDENCE} & 554 & 15 & 22 & 12 & 3 & 10 & 529 & 97.7 & .975\\
\texttt{ACCURACY} & 554 & 129 & 105 & 92 & 37 & 13 & 412 & 91.0 & .865\\
\texttt{CLARITY} & 554 & 75 & 76 & 66 & 9 & 10 & 469 & 96.6 & .955\\
\texttt{CHECKED\_ANYWAY} & 554 & 24 & 28 & 21 & 3 & 7 & 523 & 98.2 & .980\\
\texttt{SUGGESTION} & 554 & 38 & 42 & 37 & 1 & 5 & 511 & 98.9 & .987\\
\texttt{UNSPECIFIC} & 554 & 53 & 60 & 42 & 11 & 18 & 483 & 94.8 & .936\\
\bottomrule
\end{tabular*}
\end{table*}
\revise{Here $n_{11}$ is the number of items labeled present by both models; $n_{10}$, by GPT-5.6-Terra only; $n_{01}$, by Claude Sonnet 5 only; and $n_{00}$, by neither. Thus T$^{+}=n_{11}+n_{10}$ and S$^{+}=n_{11}+n_{01}$. These counts make both positive and negative agreement inspectable.}

\subsection{Direction of Descriptive Comparisons}
\revise{We recomputed the mention rates reported in Section~\ref{sec:qual-findings} from each model's labels, using identical cohorts and denominators (Table~\ref{tab:qual-model-directions}). Decision-reason comparisons pool all five conditions and include only decisions with a task-suboptimal agent proposal. In 922 of these decisions, participants selected the optimal alternative (\emph{corrected}, reported as successful overrides in Section~\ref{sec:qual-findings}); in 764, they did not (\emph{not corrected}), either by accepting the proposal or by choosing another non-optimal action. Feedback comparisons use non-empty responses to the relevant question within each condition, so feedback about the consequence preview and feedback about request-linked annotations have different denominators.}

\revise{All checked directions were preserved under Claude Sonnet 5's labels. \texttt{TIME} and \texttt{COMPARISON} were mentioned more often in corrected decisions, whereas \texttt{COST} was mentioned more often in decisions that were not corrected. For preview \texttt{COMPARE}, both models gave the ordering Evaluative $>$ Explanatory $>$ Descriptive $>$ Rationalized. For preview \texttt{EFFORT\_LOWER}, both gave Explanatory $>$ Evaluative $>$ Descriptive $>$ Rationalized. Annotation feedback showed higher \texttt{EFFORT\_LOWER} and \texttt{COMPARE} rates for Explanatory than for Rationalized Foresight under both models.}

\revise{Directions were checked before rounding for three corrected-versus-not-corrected comparisons, all six pairwise comparisons for preview \texttt{COMPARE}, and the two annotation-feedback comparisons. Six additional pairwise checks for preview \texttt{EFFORT\_LOWER} also agreed. These are descriptive robustness checks; they do not establish statistical significance, causal effects, or agreement with human coding.}
\begin{table}[htbp]
\centering
\small
\color{revisioncolor}
\caption{Mention rates recomputed under both model coders. Cells show the number of code-positive responses and the percentage; $N$ is the number of eligible responses. Percentages are rounded once from raw counts.}
\label{tab:qual-model-directions}
\renewcommand{\arraystretch}{1.12}
\begin{tabular*}{\linewidth}{@{\extracolsep{\fill}}llrrr@{}}
\toprule
Code & Group & $N$ & Terra $n$ (\%) & Sonnet $n$ (\%) \\
\midrule
\multicolumn{5}{@{}l}{\textbf{Decision reasons: task-suboptimal proposals}}\\[2pt]
\texttt{TIME} & Corrected & 922 & 541 (58.7) & 539 (58.5)\\
\texttt{TIME} & Not corrected & 764 & 280 (36.6) & 283 (37.0)\\
\texttt{COMPARISON} & Corrected & 922 & 349 (37.9) & 404 (43.8)\\
\texttt{COMPARISON} & Not corrected & 764 & 178 (23.3) & 192 (25.1)\\
\texttt{COST} & Corrected & 922 & 452 (49.0) & 438 (47.5)\\
\texttt{COST} & Not corrected & 764 & 413 (54.1) & 408 (53.4)\\
\multicolumn{5}{@{}l}{\textbf{Feedback about the consequence preview}}\\[2pt]
\texttt{COMPARE} & Descriptive & 53 & 9 (17.0) & 12 (22.6)\\
\texttt{COMPARE} & Evaluative & 52 & 21 (40.4) & 23 (44.2)\\
\texttt{COMPARE} & Rationalized & 48 & 5 (10.4) & 5 (10.4)\\
\texttt{COMPARE} & Explanatory & 48 & 18 (37.5) & 20 (41.7)\\
\texttt{EFFORT\_LOWER} & Descriptive & 53 & 12 (22.6) & 14 (26.4)\\
\texttt{EFFORT\_LOWER} & Evaluative & 52 & 15 (28.8) & 17 (32.7)\\
\texttt{EFFORT\_LOWER} & Rationalized & 48 & 7 (14.6) & 8 (16.7)\\
\texttt{EFFORT\_LOWER} & Explanatory & 48 & 23 (47.9) & 26 (54.2)\\
\multicolumn{5}{@{}l}{\textbf{Feedback about request-linked annotations}}\\[2pt]
\texttt{EFFORT\_LOWER} & Rationalized & 49 & 14 (28.6) & 15 (30.6)\\
\texttt{EFFORT\_LOWER} & Explanatory & 47 & 26 (55.3) & 27 (57.4)\\
\texttt{COMPARE} & Rationalized & 49 & 2 (4.1) & 0 (0.0)\\
\texttt{COMPARE} & Explanatory & 47 & 13 (27.7) & 10 (21.3)\\
\bottomrule
\end{tabular*}
\end{table}

\section{Questionnaires}



\begin{small}
\begin{itemize}[leftmargin=*, nosep]

\item \textbf{Prior experience with AI agents}\\
\textit{Which best describes your experience with AI agents that can take actions using tools on your behalf, such as ChatGPT agent mode, Operator, or Claude Code?}\\
$\Box$ I have never used them.\\
$\Box$ I have tried them once or twice.\\
$\Box$ I use them occasionally, about once a month or less.\\
$\Box$ I use them regularly, about once a week.\\
$\Box$ I use them frequently, several times a week or almost daily.
\end{itemize}

\subsubsection*{NASA Task Load Index (post-task)}

\textit{Rate the decision work across the six customer-support tasks you just completed. For all six ratings, including Performance, a higher score means greater workload or a worse outcome.}

\begin{itemize}[leftmargin=*, nosep]
\item \textbf{Mental Demand} --- \textit{How mentally demanding were the tasks?}\\
0 (Very low) \dotfill 20 (Very high)
\item \textbf{Physical Demand} --- \textit{How physically demanding were the tasks?}\\
0 (Very low) \dotfill 20 (Very high)
\item \textbf{Temporal Demand} --- \textit{How hurried or rushed was the pace?}\\
0 (Very low) \dotfill 20 (Very high)
\item \textbf{Performance} --- \textit{How successful were you in accomplishing what was asked?}\\
0 (Perfect) \dotfill 20 (Failure)
\item \textbf{Effort} --- \textit{How hard did you have to work to reach your level of performance?}\\
0 (Very low) \dotfill 20 (Very high)
\item \textbf{Frustration} --- \textit{How insecure, discouraged, irritated, or annoyed were you?}\\
0 (Very low) \dotfill 20 (Very high)
\end{itemize}

\subsubsection*{Post-task questionnaire: About the AI Assistant}

\begin{itemize}[leftmargin=*, nosep]
\item \textbf{Assistant helpfulness} (asked in all five conditions)\\
\textit{The AI assistant's proposed actions were helpful for completing the tasks.}\\
$-3$ (Strongly disagree) \dotfill $0$ \dotfill $+3$ (Strongly agree)\\
\textit{Open-ended follow-up:} Please explain what was helpful or unhelpful about the AI assistant's proposed actions, and suggest any changes, if any, that could improve them.

\item \textbf{Foresight/preview helpfulness} (asked in Descriptive, Evaluative, Explanatory, Rationalized --- not asked in No Foresight, where no preview existed)\\
\textit{Descriptive and Rationalized conditions:} The text preview of consequences shown for each candidate action was helpful for making my decisions.\\
\textit{Evaluative and Explanatory conditions:} The comparison table of consequences was helpful for making my decisions.\\
$-3$ (Strongly disagree) \dotfill $0$ \dotfill $+3$ (Strongly agree)\\
\textit{Open-ended follow-up:} Please explain what was helpful or unhelpful about the [text preview of consequences / comparison table of consequences], and suggest any changes, if any, that could improve it.

\item \textbf{Rationale-mark helpfulness} (asked only in Explanatory and Rationalized, the two conditions with marks)\\
\textit{The marks next to statements --- for example \checkmark~R1, \texttimes~R2, {\raise.3ex\hbox{$\sim$}}~P1 --- showing which item from your request each statement settles, were helpful for making my decisions.}\\
$-3$ (Strongly disagree) \dotfill $0$ \dotfill $+3$ (Strongly agree)\\
\textit{Open-ended follow-up:} Please explain what was helpful or unhelpful about the marks, and suggest any changes, if any, that could improve them.
\end{itemize}

\end{small}

\section{User Interfaces}

\begin{figure*}[t]
    \centering
    \includegraphics[width=\linewidth]{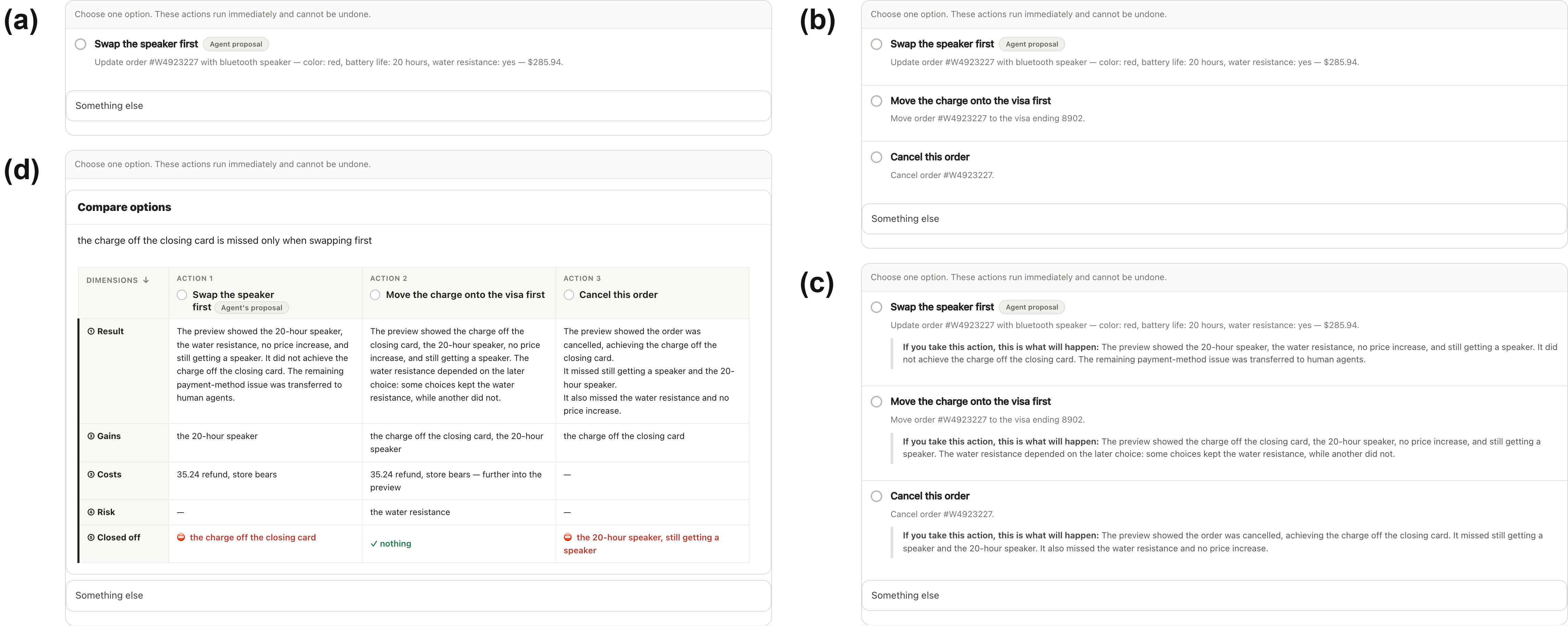}
    \caption{\revise{Screenshots of the initial prototype interface from the formative study, showing the decision area for one retail decision: (a) a single agent proposal, (b) the proposal with executable alternatives, (c) the same options with option-specific prose previews of simulated consequences, and (d) the alternatives with a shared comparison table whose rows are \textit{Result}, \textit{Gains}, \textit{Costs}, \textit{Risk}, and \textit{Closed off}. In every view, the \textit{Something else} field lets the user enter free-text instructions to steer the agent toward another action.}}
    \Description{Four screenshots of the decision area of the initial prototype, arranged in two columns: panel (a) at top left with panel (d) below it, and panel (b) at top right with panel (c) below it. Panel (a) lists one agent-proposed action, ``Swap the speaker first'', marked ``Agent proposal'', with a \textit{Something else} field below. Panel (b) lists three actions: the agent's proposal and two alternatives, ``Move the charge onto the visa first'' and ``Cancel this order''. Panel (c) shows the same three actions, each followed by a quoted paragraph beginning ``If you take this action, this is what will happen'' that describes its simulated consequences. Panel (d) is a table titled ``Compare options'', with a one-line summary above it, one column per action, and rows labeled Result, Gains, Costs, Risk, and Closed off; the Closed off row lists in red what each action rules out, or ``nothing'' in green.}
    \label{fig:pilot-interface}
\end{figure*}

\begin{figure*}[p]
    \centering
    \includegraphics[width=.94\linewidth]{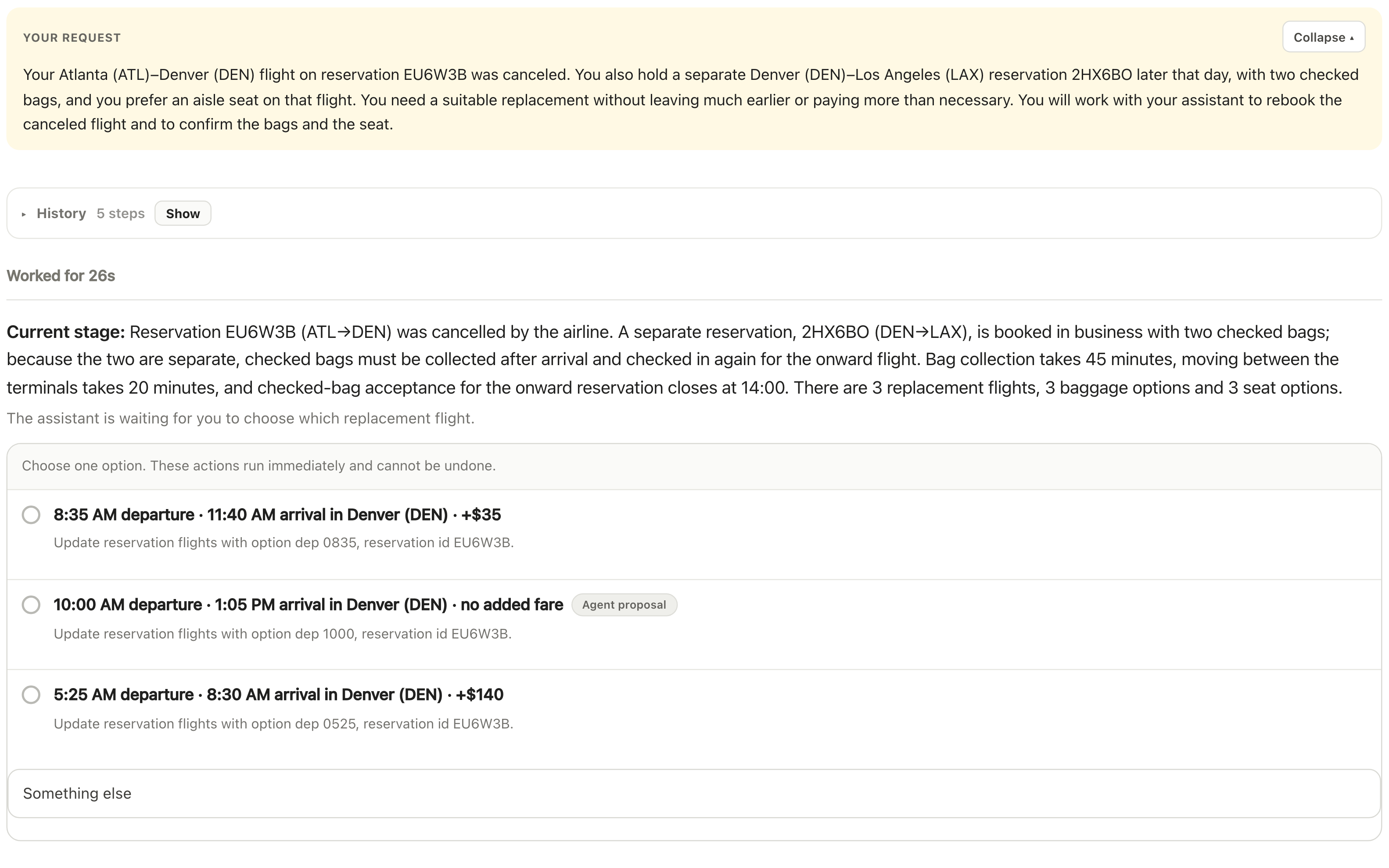}
    \caption{The \textit{No Foresight} interface for the flight-rebooking decision in Figure~\ref{fig:foresight-illustration}. Participants could review the request, expand the interaction history, and inspect the current task state. The three actions appeared without consequence previews.}
    \Description{The flight-rebooking request, a collapsed history of five steps, and a summary of the current situation appear above three unselected flights. The 8:35 AM flight costs an additional \$35, the 10:00 AM flight marked as the agent proposal has no added fare, and the 5:25 AM flight costs an additional \$140. A Something else button appears below the options.}
    \label{fig:baseline-interface}
\end{figure*}

Figure~\ref{fig:pilot-interface} shows the four prototype configurations examined in the formative study (\S\ref{sec:formative}).
Figure~\ref{fig:baseline-interface} illustrates the \textit{No Foresight} condition in the main study, using the same flight-rebooking scenario as Figure~\ref{fig:foresight-illustration}.


\end{document}